\documentclass[pdflatex,sn-nature]{sn-jnl}

\usepackage{graphicx}
\usepackage{amsmath,amssymb}
\usepackage[title]{appendix}
\usepackage{booktabs}
\usepackage{float}
\usepackage{xspace}

\newcommand{\system}{Humation\xspace}

\begin{document}

\title{Standardizing human execution for laboratory automation with agentic AI and extended reality}

\author[1]{\fnm{Yuxin} \sur{Shen}}
\author[1]{\fnm{Siqi} \sur{Zhu}}
\author[2]{\fnm{Shizhang} \sur{Wan}}
\author*[2,3]{\fnm{Lei} \sur{Liu}}\email{lliu@mail.tsinghua.edu.cn}
\author*[1]{\fnm{Wei} \sur{Liang}}\email{liangwei@bit.edu.cn}
\author*[4]{\fnm{Jiqing} \sur{Zheng}}\email{jiqing.zheng@zettalabai.com}
\author*[5]{\fnm{Jianzhu} \sur{Ma}}\email{majianzhu@tsinghua.edu.cn}

\affil[1]{\orgdiv{School of Computer Science and Technology}, \orgname{Beijing Institute of Technology}, \orgaddress{\city{Beijing}, \country{China}}}
\affil[2]{\orgdiv{Department of Chemistry}, \orgname{Tsinghua University}, \orgaddress{\city{Beijing}, \country{China}}}
\affil[3]{\orgdiv{New Cornerstone Science Laboratory, Tsinghua-Peking Center for Life Sciences, Ministry of Education Key Laboratory of Bioorganic Phosphorus Chemistry and Chemical Biology, Center for Synthetic and Systems Biology}, \orgname{Tsinghua University}, \orgaddress{\city{Beijing}, \country{China}}}
\affil[4]{\orgname{Super Charlie (Beijing) Technology Co., Ltd.}, \orgaddress{\city{Beijing}, \country{China}}}
\affil[5]{\orgdiv{Department of Electronic Engineering, Institute for AI Industry Research (AIR)}, \orgname{Tsinghua University}, \orgaddress{\city{Beijing}, \country{China}}}

\abstract{
Laboratory automation has improved experimental throughput and reproducibility by standardizing protocols, instruments, and computational workflows. However, many laboratory procedures still rely on human operators, whose execution and supervision can vary with their expertise, habits, and transient states. Here we introduce \system, which combines agentic artificial intelligence (AI) and extended reality (XR) to standardize human execution through automated supervision. Using a shared protocol graph and execution memory, three specialized agents interpret operator actions and experimental states, assess potential risks against procedural requirements, and determine whether, when, and how to intervene. Agent-level evaluations show improvements over baselines in step recognition accuracy, risk prediction precision, and expert-rated intervention quality. In two paired wet-lab studies with 20 participants, \system reduces procedural deviation counts by 79\% and 61\% compared with conventional guidance, with less variation across operators. Participants also achieve better experimental outcomes and report greater confidence. These findings point toward a broader view of laboratory automation that includes AI-based supervision of human execution alongside automated instrumentation and computational workflows.
}

\maketitle

Laboratory automation combines robotics, software, and AI to streamline and standardize experimental and computational workflows \cite{angelopoulos2024transforming,canty2024reproducibility,wu2026ai}. It spans the research cycle, from knowledge extraction and synthesis \cite{wang2025leveraging,asai2026synthesizing} and experimental design \cite{qu2026crispr} to instrument control \cite{vriza2026operating}, data analysis \cite{wang2026making,bu2026empowering,irvine2025automation}, and autonomous experimentation \cite{leonov2024integrated,rapp2024self}. These advances have improved experimental efficiency, scalability, and reproducibility \cite{wierenga2023pylabrobot,zhang2025multimodal,avci2025integrated} and reduced repetitive, labor-intensive operations \cite{bryant2023assemblytron,szymanski2023autonomous}.

Despite these advances, human operators are indispensable in many experimental workflows requiring dexterity, complex instrument handling, or multistage operations \cite{canty2025science,scheurer2025role,salazar2026adept}. Even when protocols, reagents, instruments, and measurement conditions are standardized, differences in human execution remain a source of experimental variability \cite{kim2026organoid,guan2023assessing}. Differences in operators’ expertise and technique, as well as transient states such as fatigue, may contribute to procedural deviations \cite{ozcan2026pipetting,yung2017fatigue} that can compromise experimental outcomes \cite{pandya2010strategies}. Although standard operating procedures (SOPs) establish common requirements \cite{je2021write}, operators still rely largely on their own judgment to interpret them, monitor execution, and correct deviations \cite{shen2026exploring}. Standardizing a protocol therefore does not necessarily standardize its execution.

Advances in large language models (LLMs) and vision-language models (VLMs) enable AI systems to interpret procedural knowledge and human activity in physical environments \cite{achiam2023gpt,chen2024spatialvlm,munasinghe2025videoglamm,xu2026expvid,skowronek2026multimodal}. Agentic systems build on these capabilities by incorporating memory, planning, and autonomous decision-making \cite{webb2025brain,qiu2024llm,feng2026agentic,li2026agentic} to guide operators through procedures, monitor execution, and correct errors in real time \cite{cong2025labos,lin2025human}. However, operators following the same protocol may differ in which steps they omit and how accurately they perform individual operations \cite{guan2023assessing}. The ability to detect and correct individual errors therefore does not establish whether such assistance improves adherence across an entire workflow or reduces differences in execution across operators. How automated supervision can address these differences and promote consistent execution of shared procedural requirements remains an open question.

Here we propose \system, which combines agentic AI with XR to provide stepwise guidance and automated supervision. Three specialized agents share a protocol graph and an execution memory. The protocol graph encodes experimental requirements, objects, procedural steps and their dependencies, expected and abnormal states, and the potential consequences of deviations. The memory tracks the evolving experimental context. Drawing on both, the agents adapt multi-view perception to interpret operator actions and experimental states, selectively activate specialist channels to assess emerging risks, and determine whether, when, and how to deliver context-aware XR guidance. Subsequent observations and operator feedback inform future decisions, closing the supervision loop. Agent-level evaluations showed improvements in step recognition accuracy, risk prediction precision, and expert ratings of intervention decisions. In two paired wet-lab studies with 20 participants, \system reduced procedural deviation counts by 79\% in the Bradford protein assay and 61\% in the multistage amide coupling reaction compared with conventional SOP-based guidance. Both workflows showed less variation in these counts across operators, better experimental outcomes, and greater operator confidence.

\section{Results}

\subsection{Architecture of \system}

\begin{figure}[!t]
    \centering
    \includegraphics[width=\textwidth]{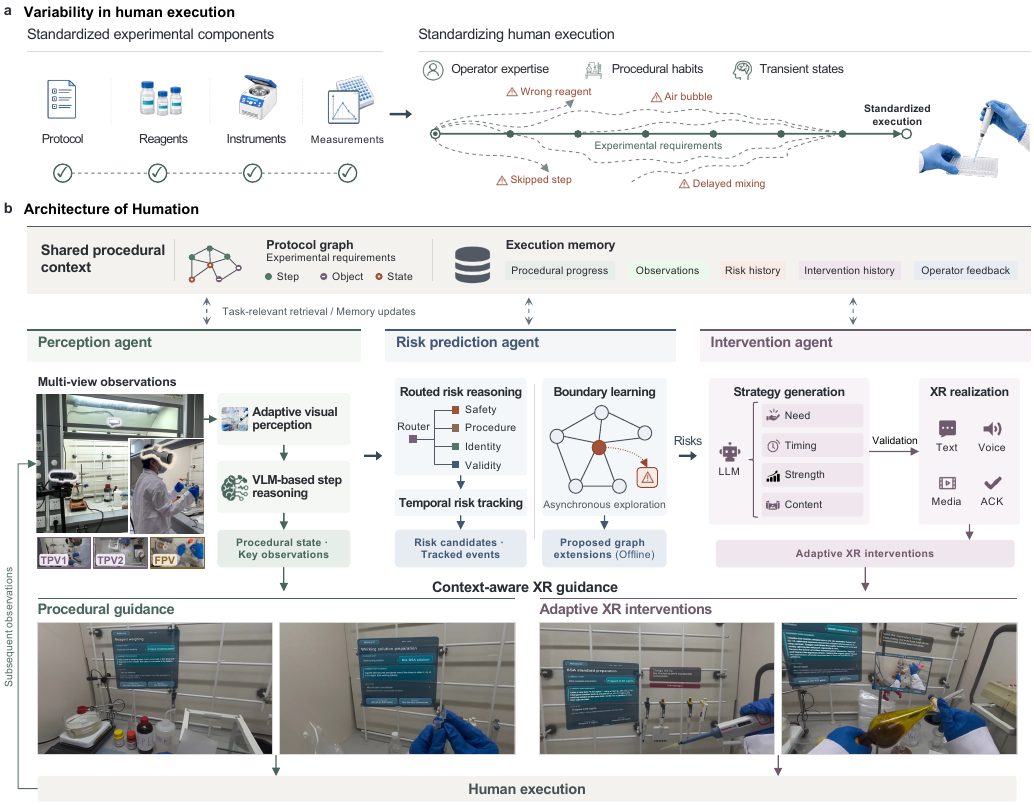}
    \caption{\textbf{Standardizing human execution with \system.}
    \textbf{a,} Variability in human execution despite standardized experimental components.
    \textbf{b,} Architecture of \system. Three specialized agents share a protocol graph and execution memory. The perception agent adapts multi-view perception to infer procedural states and extract key observations. The risk prediction agent routes assessments to specialized channels and tracks emerging risks, while asynchronous boundary learning explores gaps in protocol knowledge. The intervention agent coordinates context-aware interventions and procedural guidance via XR. Subsequent observations and operator feedback close the supervision loop.}
    \label{fig:framework}
\end{figure}

Even under standardized experimental conditions, execution can vary with operator expertise, procedural habits, and transient states (Fig.~\ref{fig:framework}a). To reduce variability, \system automates procedural supervision through three specialized agents (Fig.~\ref{fig:framework}b). Their shared protocol graph encodes experimental requirements, objects, steps and their dependencies, expected and abnormal states, and potential consequences of deviations. They update a shared execution memory with procedural progress, observations, risks, interventions, and operator feedback. Using this context, the perception agent adapts multi-view perception to infer the current procedural state and extract key observations. The risk prediction agent then selectively activates specialized reasoning channels for safety compliance, procedural correctness, material and object identity, and experimental validity. It tracks emerging risks over time. In parallel, asynchronous boundary learning explores gaps in protocol knowledge and proposes graph extensions for offline expert review. The intervention agent determines whether to intervene and selects the timing, strength, and content. \system validates and delivers multimodal interventions alongside step-specific XR guidance. Observations and operator feedback inform subsequent
decisions, closing the supervision loop.

\subsection{Protocol graph-guided adaptive visual perception}

\begin{figure}[!tp]
    \centering
    \includegraphics[width=\textwidth]{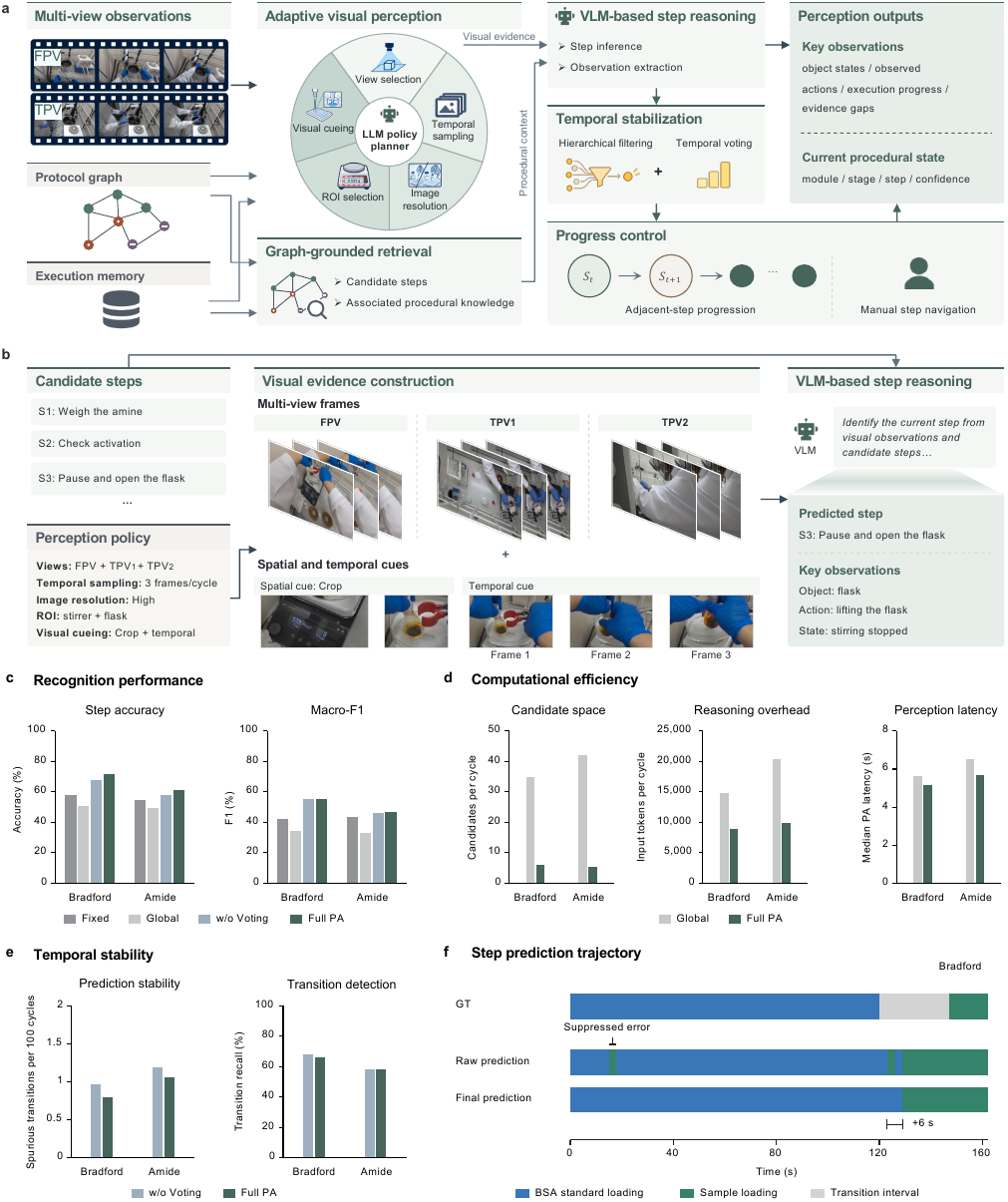}
    \caption{\textbf{Protocol graph-guided adaptive visual perception.}
    \textbf{a,} Architecture of the perception agent, which estimates the procedural state and extracts key observations.
    \textbf{b,} Adaptive visual perception during the amide coupling reaction.
    \textbf{c,} Step recognition performance of the perception agent and three baselines.
    \textbf{d,} Computational efficiency of graph-grounded and global retrieval.
    \textbf{e,} Temporal stability with and without temporal voting.
    \textbf{f,} Raw and final step predictions from the same Full PA replay in the Bradford protein assay.
    Results in \textbf{c--e} are based on data from two wet-lab studies. FPV, first-person view. TPV, third-person view. GT, ground truth.}
\label{fig:perception}
\end{figure}

The perception agent combines procedural context with visual evidence to infer the current procedural state and extract key observations (Fig.~\ref{fig:perception}a). Conventional SOPs describe how to perform procedures but often lack explicit visual cues for distinguishing steps. The protocol graph organizes procedures into a hierarchy of modules, stages, and steps, allowing higher-level context to guide step recognition. It also encodes objects, their visual identifiers, action--object relations, and expected states. In each reasoning cycle, the agent uses execution memory to retrieve candidate steps and associated knowledge from the graph, reducing search space and reasoning overhead.

Visual requirements vary across operations. Capturing a brief action, such as pressing the tare button on a balance, requires frequent sampling, whereas verifying readings or labels requires high-resolution images from suitable viewpoints. An LLM-based policy planner therefore uses procedural context and recent perceptual feedback to adjust camera views, temporal sampling, image resolution, region of interest (ROI) selection, and visual cueing (Fig.~\ref{fig:perception}a). To interpret cluttered laboratory scenes, the agent adds spatial and temporal cues to multi-view images. Spatial cues highlight relevant objects and regions through object marking, local cropping, and segmentation masks, while temporal cues capture changes in actions and object states (Fig.~\ref{fig:perception}b).

The VLM predicts the current module, stage, and step, estimates prediction confidence, and extracts key observations about operator actions and experimental states. Hierarchical filtering rejects low-confidence or inconsistent predictions, while temporal voting suppresses transient fluctuations across reasoning cycles. A progress controller regulates automatic transitions between adjacent steps according to the protocol graph. Operators can also manually navigate between steps. The procedural state guides the operator and, with key observations, informs subsequent risk prediction.

Using data from two wet-lab studies, we compared the full perception agent (Full PA) with three ablated configurations that used fixed visual perception (Fixed), retrieved steps globally (Global), or omitted temporal voting (w/o Voting). Full PA achieved the highest step accuracy and macro-F1 in both workflows (Fig.~\ref{fig:perception}c). Accuracy reached 71.45\% in the Bradford protein assay (41\% above Global and 23\% above Fixed) and 60.92\% in the amide coupling reaction (24\% above Global and 11\% above Fixed). With graph-grounded retrieval, Full PA considered over 80\% fewer candidate steps and used over 40\% fewer input tokens per cycle than Global. Candidate recall exceeded 86\% in both workflows (Extended Data Table~\ref{tab:pa_evaluation}). Full PA reduced median latency relative to Global by 8\% in the Bradford assay and 13\% in the amide coupling reaction (Fig.~\ref{fig:perception}d). Compared with w/o Voting, Full PA showed 17\% and 10\% fewer spurious step transitions per 100 cycles, respectively, with comparable transition recall (Fig.~\ref{fig:perception}e). Final predictions showed fewer transient fluctuations than raw predictions (Fig.~\ref{fig:perception}f).

\subsection{Selective routing for multichannel risk assessment}

\begin{figure}[!tp]
    \centering
    \includegraphics[width=\textwidth]{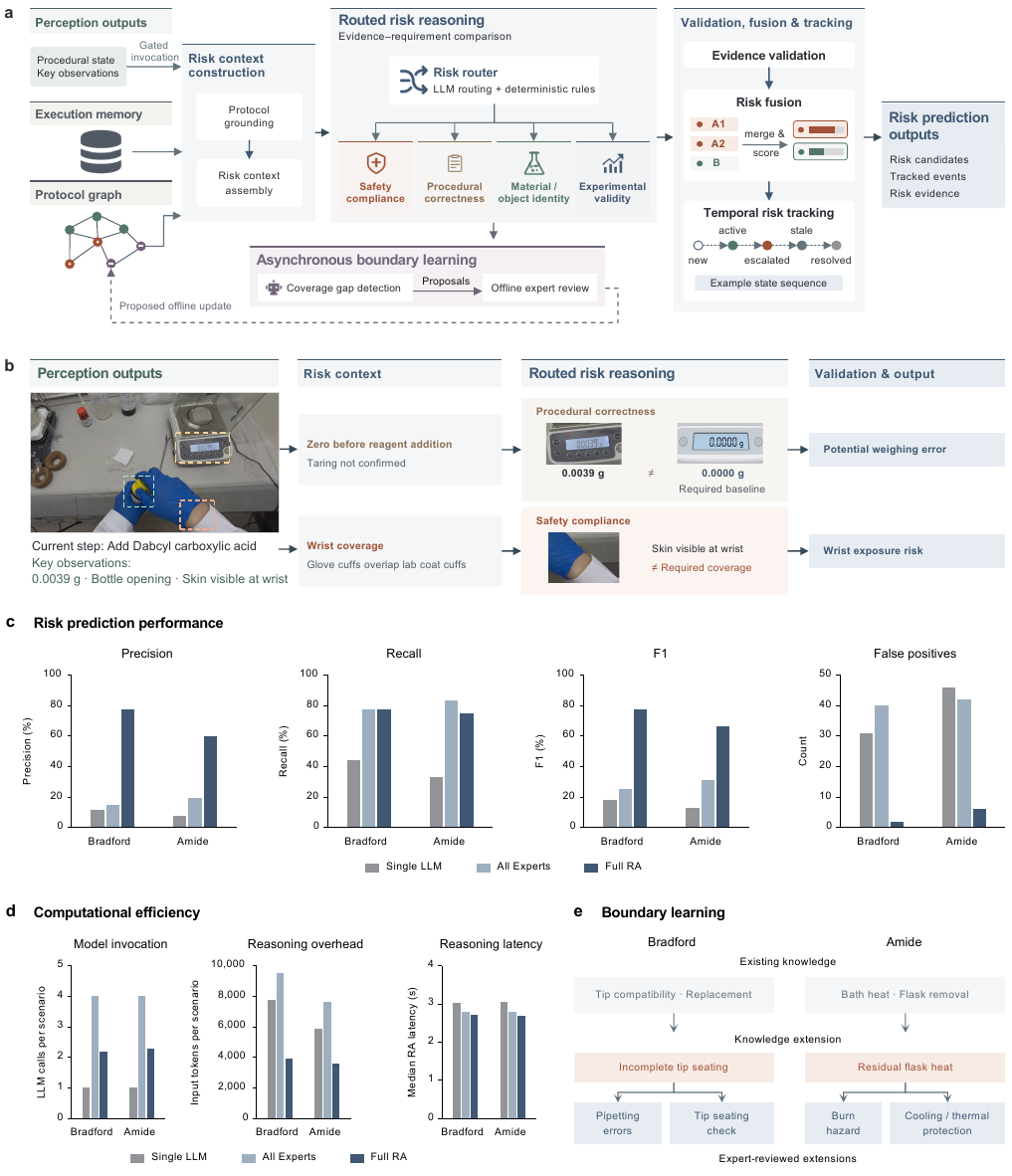}
    \caption{\textbf{Selective routing for multichannel risk assessment.}
    \textbf{a,} Architecture of the risk prediction agent, which identifies and tracks emerging risks.
    \textbf{b,} Routed risk reasoning selects relevant specialized channels to identify potential risks.
    \textbf{c,} Risk prediction performance of the full agent and two baselines.
    \textbf{d,} Computational efficiency of the full agent and two baselines.
    \textbf{e,} Expert-reviewed extensions to the protocol graph proposed by asynchronous boundary learning.
    Results in \textbf{c--d} are based on 60 scenarios derived from the two wet-lab studies.}
\label{fig:riskprediction}
\end{figure}

The risk prediction agent identifies emerging risks to enable intervention before procedural deviations compromise experimental outcomes (Fig.~\ref{fig:riskprediction}a). Changes in execution context, intervention acknowledgments, or periodic refreshes trigger risk assessment, so the agent need not run in every perception cycle. The agent retrieves relevant requirements for the current procedural state from the protocol graph and combines them with key observations and execution history. If current visual observations do not confirm step completion, the agent checks execution memory for earlier evidence. Missing evidence alone does not establish that the step was omitted.

Because different laboratory risks require different evidence and procedural knowledge, we designed four specialized channels (Fig.~\ref{fig:riskprediction}a). The safety compliance channel assesses protective measures and hazardous exposures. The procedural correctness channel examines action sequences and prerequisites. The material and object identity channel checks the consistency of reagents, samples, and equipment. The experimental validity channel assesses measurement and reaction conditions. An LLM-based router and deterministic rules select the relevant channels, avoiding unnecessary assessments and computation. Each selected channel compares task-specific evidence with procedural requirements to identify potential risks and their consequences. For example, during reagent weighing, the router activates the procedural correctness and safety compliance channels to identify a potential weighing error and wrist exposure (Fig.~\ref{fig:riskprediction}b).

The selected channels may identify related risks for the same operation. The agent validates each candidate risk against available evidence and requirements, merges redundant candidates within each channel, and assigns risk scores. To track how risks evolve, it links recurring candidates across cycles and updates their states as the corresponding channels reassess them (Fig.~\ref{fig:riskprediction}a). Risk candidates and tracked events inform intervention decisions. In parallel, asynchronous boundary learning uses procedural observations and specialist assessments to identify risks omitted or incompletely described in the protocol graph. It proposes graph extensions for offline expert review.

We evaluated the risk prediction agent on 60 scenarios (30 per workflow) sampled from the two wet-lab studies. We compared the full risk prediction agent (Full RA) with two baselines, a single LLM that assessed all four risk domains (Single LLM) and four specialists that operated in parallel (All Experts). Full RA achieved the highest precision and F1 score in both workflows (Fig.~\ref{fig:riskprediction}c), with overall values of 66.67\% and 71.11\%, respectively (Extended Data Table~\ref{tab:ra_evaluation}). Full RA detected 16 of 21 reference risks, one fewer than All Experts, while reducing false positives by 90.2\% (8 versus 82). Compared with All Experts, selective routing reduced the mean number of LLM calls and input tokens per scenario by 44\% and 56\%, respectively, and slightly reduced median latency (Fig.~\ref{fig:riskprediction}d and Extended Data Table~\ref{tab:ra_evaluation}). Offline expert review of boundary learning proposals from the same studies also identified six extensions to the protocol graph (see Fig.~\ref{fig:riskprediction}e for examples). Two captured previously unspecified risk mechanisms, and four refined existing knowledge. Extended Data Table~\ref{tab:boundary_learning} provides representative examples of graph extensions.

\subsection{Context-aware intervention decisions}

\begin{figure}[!t]
    \centering
    \includegraphics[width=\textwidth]{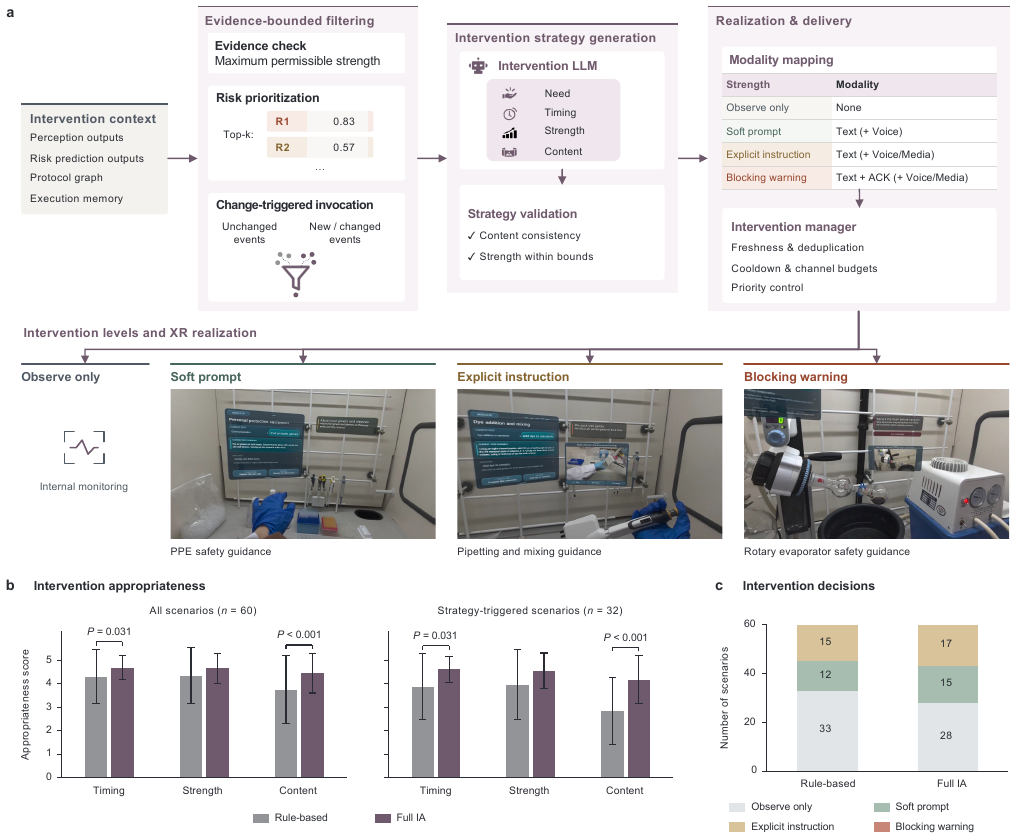}
    \caption{\textbf{Context-aware intervention decisions.}
    \textbf{a,} Architecture of the intervention agent, which delivers context-aware XR interventions.
    \textbf{b,} Intervention appropriateness for the full agent and the rule-based baseline across all scenarios and strategy-triggered scenarios. Timing, strength, and content were each rated on a five-point scale. Bars show the mean $\pm$ standard deviation (s.d.). We calculated $P$ values using two-sided exact Wilcoxon signed-rank tests and applied the Holm correction across the three metrics within each scenario set.
    \textbf{c,} Distribution of intervention decisions for the full agent and the rule-based baseline.
    Results in \textbf{b--c} are based on the same 60 scenarios used to evaluate the risk prediction agent. ACK, operator acknowledgment.}
    \label{fig:intervention}
\end{figure}

The intervention agent aims to prevent or correct procedural deviations through timely, context-aware XR interventions while minimizing unnecessary interruptions (Fig.~\ref{fig:intervention}a). It combines perception and risk prediction outputs with information from the protocol graph and execution memory. To keep interventions proportionate to the available evidence, the agent uses current observations and protocol requirements to set the maximum intervention strength for each risk. It then ranks eligible candidates by risk score, procedural relevance, and tracked event state to identify those requiring immediate attention. Only newly eligible risks or those with meaningful changes in state, priority, or target context trigger strategy generation. Procedural checkpoints can independently trigger rule-based preventive reminders.

For selected risks, the intervention LLM considers the current action, upcoming steps, and recent interventions to propose a strategy specifying whether to intervene and, if so, the timing, strength, and content of the intervention. Strategy validation ensures that the content is consistent and that intervention strength remains within the limits set by the evidence. The agent can continue monitoring without guidance, issue a soft prompt, provide explicit corrective instructions, or present a blocking warning requiring operator acknowledgment. Different intervention strengths correspond to different combinations of XR modalities, including on-screen text, speech, and reference media (Fig.~\ref{fig:intervention}a). Before delivery to the XR client, a server-side manager checks that interventions remain current, removes duplicates, and manages cooldown periods, channel budgets, and priorities. Operator feedback informs subsequent decisions.

We compared the full intervention agent (Full IA) with a rule-based baseline (Rule-based) on the same 60 scenarios used to assess risk prediction. Full IA received higher mean expert ratings for timing, strength, and content (Fig.~\ref{fig:intervention}b). The differences were statistically significant for timing (4.70 versus 4.30, adjusted $P = 0.031$) and content (4.47 versus 3.75, adjusted $P < 0.001$). In the 32 scenarios that triggered strategy generation, the mean content score was 4.19 for Full IA and 2.84 for the baseline. Full IA recommended intervention in all 32 scenarios, whereas the baseline recommended intervention in 27 and selected the Observe only option in five. Figure~\ref{fig:intervention}c shows the distribution of intervention decisions across all 60 scenarios, and Extended Data Table~\ref{tab:ia_evaluation} reports the detailed evaluation results.

\subsection{Real-world validation of \system in wet-lab workflows}

\begin{figure}[!tp]
    \centering
    \includegraphics[width=\textwidth]{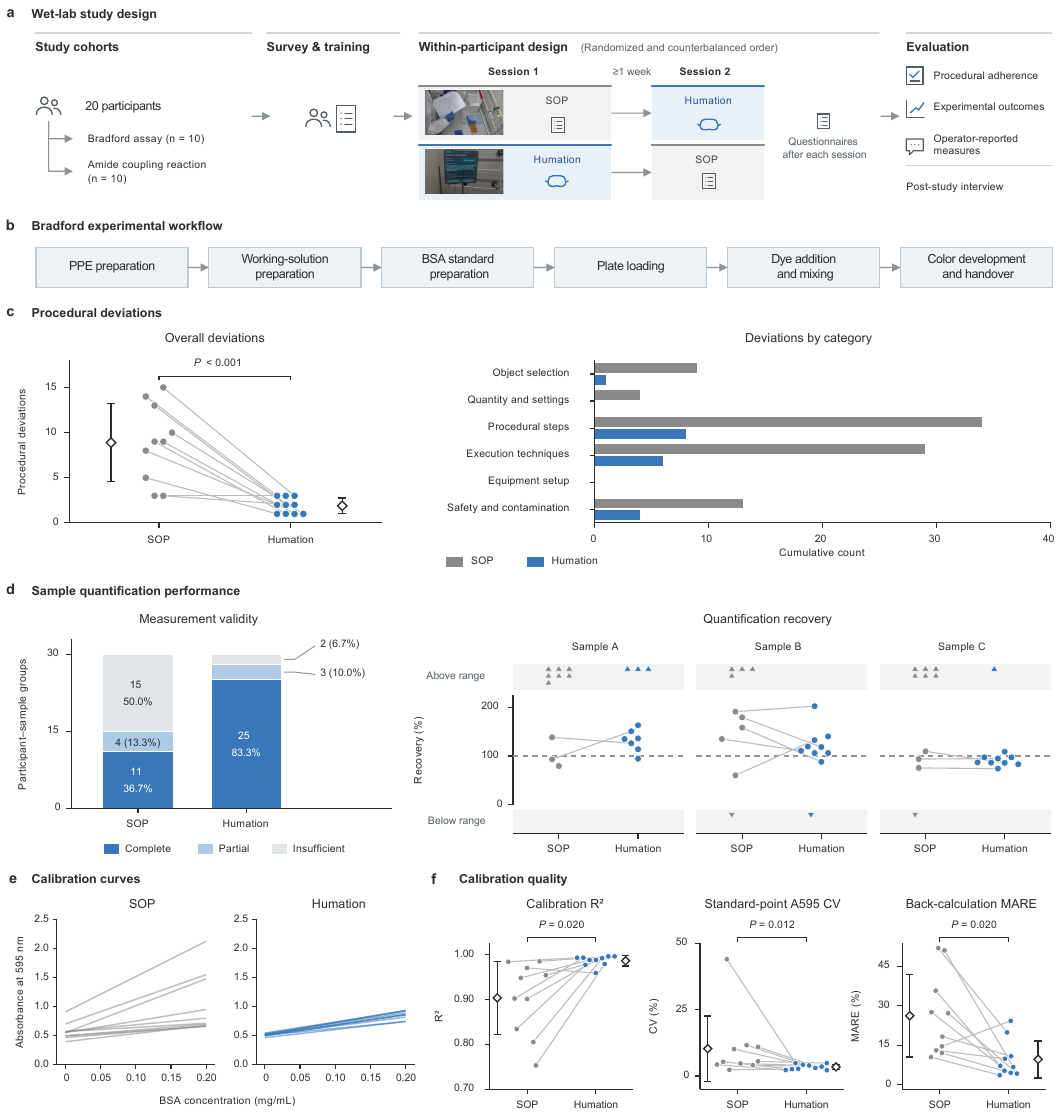}
    \caption{\textbf{Real-world validation of \system in the Bradford protein assay.}
    \textbf{a,} Experimental design of the two wet-lab studies.
    \textbf{b,} Experimental workflow for the Bradford protein assay.
    \textbf{c,} Procedural deviation counts per participant and totals by category.
    \textbf{d,} Sample quantification performance, including measurement validity and recovery. Recovery is shown only when all three replicates are valid. Each triangle represents a measurement set with at least one out-of-range reading.
    \textbf{e,} Participant-specific calibration curves.
    \textbf{f,} Calibration quality assessed by $R^2$, the mean coefficient of variation (CV) of absorbance at 595~nm ($A_{595}$) across standards, and the mean absolute relative error (MARE) of back-calculated concentrations.
    Panels \textbf{c--f} compare the SOP and \system conditions.
    In \textbf{c} and \textbf{f}, dots represent participants, lines connect paired observations, hollow diamonds indicate means, and error bars show $\pm$~s.d. ($n=10$ participants).
    We used two-sided paired $t$-tests for deviation counts, $R^2$, and MARE, and a two-sided exact Wilcoxon signed-rank test for $A_{595}$ CV. We applied the Holm correction across the three comparisons in \textbf{f}.}
    \label{fig:bradford}
\end{figure}

We conducted two wet-lab studies involving 20 participants to assess whether \system could standardize human execution and improve experimental outcomes (Fig.~\ref{fig:bradford}a). The Bradford protein assay requires precise liquid handling, reagent preparation, and mixing, whereas the multistage amide coupling reaction requires operators to handle multiple instruments and monitor reaction progress. Each study enrolled a separate cohort of ten participants. Participants performed the same workflow twice, once following a printed SOP and once with context-aware XR guidance from \system. The order of the two conditions was randomized and counterbalanced within each study, with at least one week between sessions. Extended Data Fig.~\ref{fig:ed_xr_demonstrations} illustrates XR guidance in both workflows.

\subsection{Performance in the Bradford protein assay}
In the Bradford protein assay (Fig.~\ref{fig:bradford}b), the mean number of procedural deviations per participant fell by 78.7\%, from 8.9 with SOP-based guidance to 1.9 with \system assistance. The mean paired reduction was 7.0 (95\% confidence interval (CI) 4.0--10.0, $P < 0.001$, Fig.~\ref{fig:bradford}c). Nine of the ten participants had fewer deviations with \system. Between-participant variability in deviation counts also decreased, with the s.d. falling from 4.31 to 0.88 (s.d. ratio 0.203, 95\% bootstrap CI 0.134--0.309, Extended Data Table~\ref{tab:ed_deviation_stats}). Most of the overall reduction (70\%) came from fewer deviations involving procedural steps (34 to 8) and execution techniques (29 to 6). For example, participants omitted fewer mixing steps and made fewer errors when attaching pipette tips and aspirating liquid.

To examine whether improved procedural adherence translated into more reliable protein measurements, we compared measurement validity and recovery under the two guidance conditions (Fig.~\ref{fig:bradford}d). The proportion of measurement sets with three valid replicates more than doubled, from 36.7\% (11 of 30) with SOP-based guidance to 83.3\% (25 of 30) with \system assistance. The proportion of sets with fewer than two valid replicates fell from 50.0\% to 6.7\%. Measurement completeness improved across all three samples. Recovery changes varied by sample. For sample B, recovery was closer to 100\% with \system assistance in four of the five participants with complete measurement sets under both conditions.

We further assessed measurement reliability by examining calibration quality and technical repeatability using protein standards of known concentrations. Calibration curves clustered more closely across participants with \system assistance than with SOP-based guidance (Fig.~\ref{fig:bradford}e and Extended Data Fig.~\ref{fig:ed_bradford_calibration}). Mean calibration $R^2$ increased from 0.904 to 0.986 (adjusted $P = 0.020$). The mean CV of $A_{595}$ across standards decreased from 10.29\% to 3.40\% (adjusted $P = 0.012$), and the MARE of back-calculated concentrations decreased from 26.16\% to 9.56\% (adjusted $P = 0.020$, Fig.~\ref{fig:bradford}f and Extended Data Table~\ref{tab:ed_bradford_calibration_stats}). In eight of the ten participants, a higher calibration $R^2$ was accompanied by less variability among replicate absorbance measurements and smaller errors in back-calculated standard concentrations.

\subsection{Performance in the amide coupling reaction}

\begin{figure}[!tp]
    \centering
    \includegraphics[width=\textwidth]{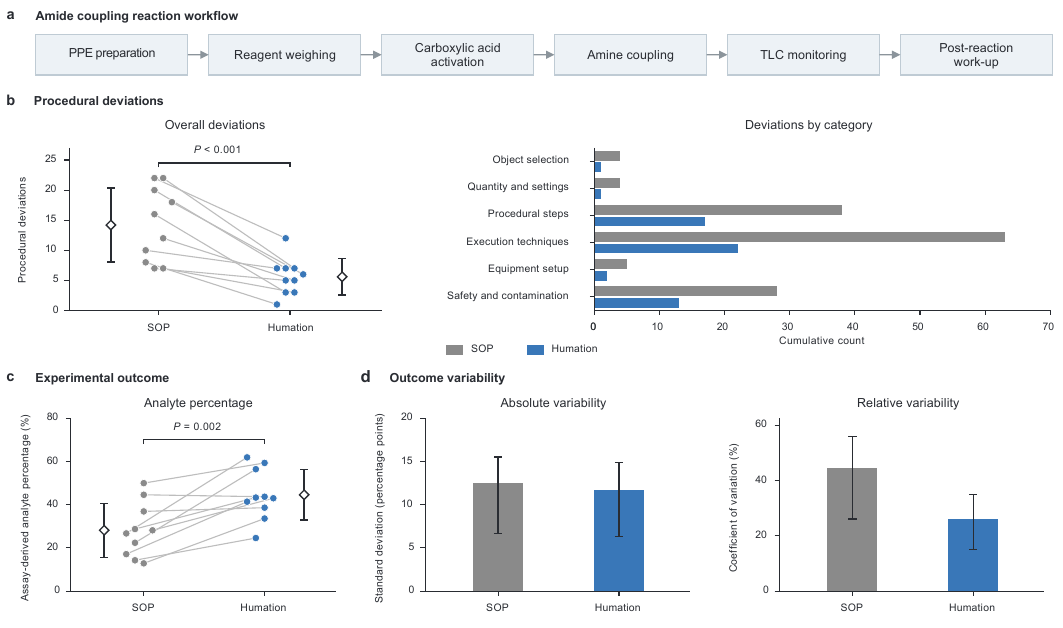}
    \caption{\textbf{Real-world validation of \system in the amide coupling reaction.}
    \textbf{a,} Experimental workflow for the amide coupling reaction.
    \textbf{b,} Procedural deviation counts per participant and totals by category.
    \textbf{c,} Assay-derived analyte percentage in crude products.
    \textbf{d,} Between-participant variability in assay-derived analyte percentages, expressed as the s.d. and CV.
    In \textbf{b} and \textbf{c}, dots represent participants, lines connect paired observations, hollow diamonds indicate means, and error bars show $\pm$~s.d. ($n=10$ participants).
    In \textbf{d}, error bars indicate 95\% bootstrap CIs.
    We used two-sided paired $t$-tests for deviation counts and assay-derived analyte percentages.}
    \label{fig:amide}
\end{figure}

In the amide coupling reaction (Fig.~\ref{fig:amide}a), all ten participants had fewer procedural deviations with \system assistance than with SOP-based guidance. The mean count per participant fell by 60.6\%, from 14.2 to 5.6. The mean paired reduction was 8.6 (95\% CI 5.3--11.9, $P < 0.001$, Fig.~\ref{fig:amide}b). Between-participant variability in deviation counts also decreased, with the s.d. falling from 6.12 to 3.03 (s.d. ratio 0.494, 95\% bootstrap CI 0.252--0.718, Extended Data Table~\ref{tab:ed_deviation_stats}). As in the Bradford protein assay, most of the reduction (72\%) came from fewer deviations involving execution techniques (63 to 22) and procedural steps (38 to 17). For example, participants made fewer errors when weighing reagents and omitted fewer thin-layer chromatography (TLC) checks and prescribed washing steps.

To examine whether better reaction outcomes accompanied improved procedural adherence, we used an absorbance-based assay to estimate the target-product-equivalent content of the crude products (Fig.~\ref{fig:amide}c). The mean assay-derived analyte percentage increased from 28.16\% with SOP-based guidance to 44.57\% with \system assistance, with a mean paired increase of 16.41 percentage points (95\% CI 7.64--25.17, $P = 0.002$). In nine of the ten participants, fewer procedural deviations were accompanied by higher assay-derived analyte percentages. The remaining participant showed a decrease of only 0.91 percentage points.

We further examined whether reaction outcomes were more consistent across participants (Fig.~\ref{fig:amide}d). The CV decreased from 44.37\% to 26.21\% (difference of $-18.16$ percentage points, 95\% bootstrap CI $-30.46$ to $-2.26$). The s.d. decreased slightly from 12.50 to 11.68 percentage points, with no clear evidence of reduced absolute variability (s.d. ratio 0.935, 95\% bootstrap CI 0.562--1.745). The lower relative variability thus largely reflected the higher mean assay-derived analyte percentage. Extended Data Table~\ref{tab:ed_chemical_outcomes} reports individual outcomes and detailed statistical results.

\subsection{Operator experience across both workflows}
With \system assistance, mean NASA Task Load Index (NASA-TLX) scores decreased by approximately 12 points in the Bradford protein assay (43.75 to 31.58, $P = 0.249$) and the amide coupling reaction (52.42 to 39.83, $P = 0.037$). Seven of ten participants in each study reported lower workload, although the mean reduction was statistically significant only for the amide coupling reaction (Extended Data Fig.~\ref{fig:ed_operator_measures}). In this workflow, participants reported lower mental demand (55.00 to 37.00, adjusted $P = 0.029$) and effort (59.00 to 47.50, adjusted $P = 0.039$) with \system.

Participants reported greater task confidence and higher perceived usability with \system in both workflows. Mean task confidence increased from 3.50 to 4.40 in the Bradford protein assay ($P = 0.031$) and from 3.33 to 4.37 in the amide coupling reaction ($P = 0.002$) on a five-point scale. In the amide coupling reaction, all ten participants reported greater task confidence, with the largest improvement observed in confidence in procedural compliance (2.80 to 4.00, adjusted $P = 0.012$). Mean adapted System Usability Scale (SUS) scores increased by approximately 25 points in both workflows, from 51.00 to 76.50 in the Bradford protein assay ($P = 0.017$) and from 49.75 to 74.00 in the amide coupling reaction ($P = 0.004$).

Participants rated \system favorably in both studies, with median ratings ranging from 4.0 to 4.5 on a five-point scale for perceived guidance accuracy, acceptance of risk warnings, and overall trust. In interviews, participants in both studies valued \system for its multimodal guidance and context-specific reminders that helped prevent omissions. Stepwise guidance also helped participants find instructions more easily and follow lengthy protocols. Reported limitations included occasional issues with reminder timing and repetition, fatigue from prolonged headset use, and visual occlusion during precise manipulations. Participants suggested tailoring guidance to their experience level and highlighting relevant reagents and equipment directly in the workspace.

\section{Discussion}
Our findings suggest that \system, which combines stepwise XR guidance with automated supervision, can help standardize human execution in laboratory workflows. In both wet-lab studies, participants had fewer procedural deviations on average with \system assistance than with a printed SOP, and deviation counts varied less across participants. Fewer omissions and errors in manual technique highlight the importance of monitoring how operators perform each step and whether they complete it.

Multimodal AI systems can capture and transfer laboratory expertise \cite{skowronek2026multimodal} and provide real-time guidance and error correction \cite{cong2025labos,lin2025human}. Even with identical instructions, operators may perform the same step differently \cite{sodervik2021fostering}. Deviations can affect subsequent steps, leaving fewer opportunities for correction. For example, a weighing error may be difficult to correct once the reagent enters the reaction mixture. \system continuously compares observed actions and experimental states with procedural requirements to assess emerging risks and decide whether and when to intervene. Subsequent observations and operator feedback help determine whether risks persist and warrant further intervention, closing the supervision loop.

Information needed for supervision varies across laboratory operations. Procedural knowledge allows \system to adapt visual perception and focus risk assessment on the operation's requirements, reducing unnecessary computation and false positives. However, even targeted observations may be incomplete when actions are brief or occluded. This creates a trade-off between gathering sufficient evidence and intervening before a deviation affects subsequent steps. Matching intervention strength to available evidence helps manage this trade-off \cite{horvitz1999principles}. A timely reminder to verify a step may be appropriate when the evidence is insufficient to justify corrective instructions.

The appropriate level of guidance may depend on operator experience and task familiarity \cite{kalyuga2009expertise}. Participants reported greater confidence and higher perceived usability with \system and particularly valued proactive risk warnings and multimodal guidance. Combining proactive supervision with personalized guidance could allow operators to control the level of instructional detail while receiving timely feedback on emerging risks, preserving operator autonomy while promoting consistent execution.

Whether standardizing human execution leads to more reproducible experimental outcomes depends on the nature and consequences of the deviations prevented. Mean experimental performance may improve without a corresponding reduction in variability across operators. Understanding how specific deviations affect experimental outcomes could help prioritize interventions most likely to improve reproducibility.

This study has several limitations. Occlusion and brief actions can cause perceptual errors. Each new workflow requires a reliable protocol graph and tailored configuration. Our small cohorts limit generalizability, and the comparison with a printed SOP cannot isolate the contributions of agentic reasoning, multimedia guidance, and XR delivery. Headset-related fatigue and visual obstruction raise ergonomic and safety concerns. The short study duration precluded assessment of long-term effects on skill acquisition, knowledge retention, and dependence on \system.

Longitudinal studies across laboratories could test whether gains in procedural adherence persist after assistance is withdrawn and translate into more reproducible outcomes. Integrating instrument readings, environmental sensing, and robotic execution with the protocol graph could help operators, AI agents, and automated instruments coordinate their actions based on shared procedural requirements and real-time experimental states. More broadly, we propose that laboratory automation can encompass the supervision of human execution, extending standardization to tasks requiring human dexterity, flexibility, and judgment.

\section{Methods}
\subsection{Protocol graph construction}
We used the same offline LLM-assisted pipeline to construct a protocol graph for each workflow. Given a manually prepared SOP, \texttt{qwen3.7-plus} extracted and organized procedural knowledge according to predefined schemas. A unique source label linked each standard step to the original SOP.

Each protocol graph had four layers. The Global layer specified the experimental objective, protocol-wide constraints, critical parameters, and admissible tolerances. The Object layer linked physical entities such as reagents and instruments to contextual details such as well positions and target quantities. The Procedure layer organized operations into a module--stage--step hierarchy and linked potential errors to the corresponding steps. Each step represented a discrete, observable operation and served as a candidate for procedural state inference. The State layer linked standard operations to expected states and erroneous operations to potential abnormal states. It also encoded how unmet requirements or unresolved abnormal states could affect subsequent steps.

We merged the four layers into a single graph for each workflow. Automated checks confirmed coverage of all SOP steps, unique identifiers, valid references to objects and steps, and consistency across layers. Human reviewers verified both graphs before deployment. The final graphs contained 35 standard steps for the Bradford protein assay and 42 for the amide coupling reaction.

\subsection{Agent implementation and coordination}
Each of the three agents in \system used one or more foundation models with prompts and inference settings tailored to its core tasks (Fig.~\ref{fig:framework}b). The perception agent used an LLM to generate perception policies and a VLM to infer procedural states and extract key observations from multi-view images. The risk prediction agent used a dedicated routing LLM to select specialist channels and a separate LLM for parallel risk assessment and asynchronous boundary learning. The intervention agent used the same model as the risk specialists to generate context-aware intervention strategies.

Both workflows used the same Qwen models (one VLM and three LLMs) without task-specific fine-tuning. We deployed multiple instances locally using vLLM~\cite{kwon2023efficient} for parallel inference. The three agents ran asynchronously and exchanged structured outputs. During each session, they retrieved procedural requirements from a fixed protocol graph and updated a shared execution memory with observations, procedural progress, risk states, intervention history, and operator feedback. Deterministic rules governed model invocation and output validation. When an agent's queue was full, a new task could replace the oldest pending task. Following manual step navigation, outdated results could no longer modify the current execution state.

\subsection{Implementation of the perception agent}
The perception agent used multi-view images and the protocol graph to infer the current procedural state and extract key observations. We acquired first-person images through ARKit on Apple Vision Pro and third-person images using Orbbec Astra 2 cameras. We used three external cameras for the Bradford protein assay and four for the amide coupling reaction. Depending on the experimental phase, one or two external views supplemented the first-person view for online inference. A server-side scheduler requested two to four frames per active camera in each nominal 3-s cycle. We recorded continuous video for offline agent evaluation and to assess procedural deviations.

The perception agent retrieved candidate steps from the current stage and subsequent stages permitted by the protocol graph. An LLM-based planner asynchronously updated the perception policy in response to stage transitions, deteriorating visual evidence, or persistent evidence gaps. The policy specified camera views, sampling density, image resolution, regions of interest, and visual cueing methods. The VLM combined multi-view images, visual cues, and retrieved procedural knowledge to predict the current module, stage, and step. It also reported prediction confidence, observed actions, object states, and evidence gaps.

The agent excluded invalid predictions and those with confidence below 0.45 from temporal stabilization. Within a sliding window of five observations, module estimates required at least three supporting votes and stage estimates at least two. During online execution, a separate server-side controller restricted automatic advancement to the next step and required supporting evidence from at least two distinct capture cycles. Advancement after designated reaction waiting periods required explicit operator confirmation.

\subsection{Implementation of the risk prediction agent}
The risk prediction agent assessed key observations against protocol requirements to identify and track emerging risks. Changes in procedural progress, operator actions, available evidence, or perceptual uncertainty could trigger an assessment, as could intervention acknowledgments and periodic refreshes. An LLM-based router and deterministic rules were selected among four specialist channels covering safety compliance, procedural correctness, material and object identity, and experimental validity. The selected specialists assessed risks in parallel. The agent validated candidate risks against available evidence and protocol requirements and merged equivalent candidates within each channel.

We assigned each candidate risk a heuristic priority score
\begin{equation}
R = \frac{s\,i\,c}{\max(1,h)},
\label{eq:risk_score}
\end{equation}
where $s$, $i$, and $c$ denote severity, irreversibility, and risk confidence, respectively, each ranging from 0 to 1. The time horizon $h$ is expressed in capture cycles. Specialists reported severity and confidence, and the system assigned missing parameters using deterministic rules.

The agent tracked recurring risks across assessments and updated event states according to changes in risk scores and subsequent assessments by the corresponding specialist channels. In parallel, asynchronous boundary learning used procedural observations and specialist assessments to identify gaps in protocol knowledge. The system stored proposed graph extensions separately for offline expert review without modifying the active protocol graph.

\subsection{Implementation of the intervention agent}
The intervention agent used validated risks and available evidence to determine whether, when, and how to intervene. For each risk, it first set the maximum intervention strength based on current observations and protocol requirements. The four levels were observe only, soft prompt, explicit instruction, and blocking warning. The agent ranked eligible risks by the intervention priority score
\begin{equation}
S = \operatorname{clip}_{[0,1]}
\left(0.65R + 0.25P + 0.10E\right),
\label{eq:intervention_priority}
\end{equation}
where $R$ is the risk score, $P$ represents procedural relevance, and $E$ reflects the priority and persistence of the tracked risk event. The agent retained up to three candidates and directed guidance to the highest-ranked risk warranting intervention.

Newly eligible risks or meaningful changes in risk state, priority, or target context could trigger strategy generation. The intervention LLM recommended whether to intervene and, if so, proposed the timing, strength, target, and content. Deterministic checks assessed each proposal against the available evidence and protocol requirements. Procedural checkpoints could independently trigger rule-based preventive reminders.

A server-side manager removed duplicate messages and scheduled interventions by priority and cooldown period. The server transmitted validated interventions via WebSocket to an Apple Vision Pro application developed using Unity and PolySpatial for visionOS. Movable panels displayed guidance, optionally accompanied by synthesized speech, reference images, or videos. Blocking warnings required explicit operator acknowledgment, which informed subsequent risk assessments and intervention decisions.

\subsection{Agent-level evaluation}
We evaluated the three agents offline using recordings and execution logs from the two wet-lab studies.

Offline evaluation of the perception agent used first- and third-person recordings from 20 \system-assisted sessions, ten per workflow. All configurations shared the same observation timestamps and nominal 3-s windows but maintained separate procedural states and execution histories. Manual annotations supplied only the current module. Manual step navigation was excluded from replay. We compared the full perception agent (Full PA) with three ablated configurations. Fixed used constant sampling and image resolution. Global retrieved all protocol steps while retaining module-level constraints on predictions. The w/o Voting configuration disabled temporal voting while retaining confidence filtering and prediction validity checks.

Reference step labels were derived from manual video annotations, allowing multiple admissible labels at uncertain step boundaries. Predictions matching any admissible label were counted as correct, and missing predictions as incorrect. We pooled observations across sessions within each workflow to calculate step accuracy and macro-averaged precision, recall, and F1. Candidate recall measured retrieval coverage. Computational efficiency metrics included candidate counts, input token counts for step reasoning, and median processing latency. Temporal stability was assessed using spurious step transitions per 100 cycles and recall of annotated transitions.

We evaluated the risk prediction agent on 60 non-overlapping scenarios randomly sampled from recordings of \system-assisted sessions (30 per workflow). All configurations received the same manually verified observations, protocol context, and available execution history up to a predefined observation cutoff. We reset agent states before each scenario and disabled asynchronous boundary learning. Single LLM assessed all four risk domains in one model call. All Experts activated all four specialists in parallel, whereas Full RA used selective routing. Both shared specialist prompts and mechanisms for evidence validation, risk consolidation, and event tracking. 

Reviewers blinded to configuration assessed additional risks absent from the initial manual annotations against the recordings and protocol requirements. Supported risks were added to the reference set used to evaluate all three configurations. We calculated precision, recall, and F1 from pooled event counts within each workflow and overall. Computational efficiency metrics included mean model calls and input tokens per scenario and median processing latency. Asynchronous boundary learning was evaluated separately using execution logs from 20 \system-assisted sessions. We grouped candidate risks and proposed graph extensions by risk mechanism and procedural context. Domain experts assessed shortlisted proposals for scientific validity, procedural relevance, and their contribution to existing protocol knowledge.

The intervention agent was evaluated on the same 60 scenarios used for risk prediction. Full IA generated intervention strategies using the intervention LLM, whereas the rule-based baseline (Rule-based) used deterministic rules. Both configurations received identical manually verified observations, protocol context, and risk information available at the observation cutoff. They shared the same mechanisms for evidence-bounded filtering, risk prioritization, strategy triggering, and validation.

One domain expert blinded to configuration rated timing, strength, and content separately on a five-point scale. Ratings included the appropriateness of withholding guidance. We analyzed ratings across all scenarios and separately according to whether strategy generation was triggered, both overall and by workflow. We compared paired scenario-level ratings using two-sided exact Wilcoxon signed-rank tests with Holm correction across the three dimensions within each scenario set and workflow. We also summarized the distribution of intervention decisions for each configuration.

\subsection{Study design and participants}
Both studies used a within-participant design, with separate cohorts of 10 participants for the Bradford protein assay and the amide coupling reaction. We recruited participants through advertisements in the university community. Eligibility was limited to individuals with no more than three years of wet-lab experience. All participants provided written informed consent and received monetary compensation. Written informed consent was obtained for publication of de-identified participant images and video excerpts. Before testing, participants were trained to use the XR headset and relevant laboratory equipment. Each participant performed the same workflow twice, once with a printed SOP and once with XR guidance from \system. Condition order was randomized and counterbalanced within each study, with five participants assigned to each sequence and at least one week between sessions. Both conditions used the same protocol, reagents, and laboratory equipment.

\subsection{Experimental workflows}
The Bradford protein assay \cite{bradford1976rapid} involved quantifying protein concentrations in three samples (Fig.~\ref{fig:bradford}b). Participants prepared eight bovine serum albumin (BSA) standards, loaded the standards and samples in triplicate into a 96-well microplate, added the dye, and mixed the solutions. After color development, designated personnel measured absorbance. The amide coupling reaction involved reagent weighing, carboxylic acid activation, amine coupling, and reaction monitoring by TLC (Fig.~\ref{fig:amide}a). Participants performed liquid--liquid extraction, aqueous washing, and rotary evaporation before submitting the crude products for quantification.

\subsection{Assessment of procedural deviations}
We defined a procedural deviation as a failure to meet a requirement of the SOP. We collected multi-view video recordings under both guidance conditions. A multimodal LLM (Qwen3.8-27B) generated preliminary deviation annotations. Using a custom web-based platform, two reviewers examined complete recordings against the  SOP, corrected or removed erroneous annotations, and added missed deviations. The recordings contained no explicit labels identifying the condition. Disagreements were resolved by consensus. Only human-confirmed deviations were included.

We retrospectively identified procedural deviations from the recordings and protocols and grouped them into six categories covering object selection, quantity and settings, procedural steps, execution techniques, equipment setup, and safety and contamination. Within each workflow, we applied the same definitions in both conditions. We used participant-level procedural deviation counts for paired comparisons and summed them across participants to obtain category totals for each condition. For each workflow, we calculated the percentage reduction in total deviations relative to the SOP condition.

\subsection{Analysis of the Bradford protein assay}
Absorbance at 595~nm was measured using a Varioskan LUX microplate reader (Thermo Fisher Scientific). For each participant and guidance condition, we fitted a linear calibration curve by ordinary least squares using the mean absorbance of three technical replicates at each of eight BSA concentrations. Calibration quality was assessed using the $R^2$ of the eight-point calibration curve and the MARE of back-calculated concentrations for the seven nonzero standards. Technical repeatability was assessed using the mean CV of replicate $A_{595}$ measurements across all eight standards.

Sample quantification used instrument-reported concentrations with extrapolation disabled. A replicate was valid if both absorbance and concentration were available and the concentration fell within the operational range of 0.02--0.20~mg/mL. Measurement sets were classified as complete (three valid replicates), partial (two), or insufficient (fewer than two). For complete sets only, recovery was calculated as the mean measured concentration expressed as a percentage of the reference concentration.

\subsection{Analysis of crude products from the amide coupling reaction}
Crude products were dissolved in acetonitrile, and absorbance was measured at 454~nm using a Varioskan LUX microplate reader. The purified target product served as the calibration standard. For each participant and guidance condition, we expressed the mean target-product-equivalent concentration across three technical replicates as a percentage of the nominal crude-product concentration. We compared absolute variability across participants using the s.d. ratio (\system/SOP) and relative variability using the CV difference (\system minus SOP).

\subsection{Operator-reported measures}
Participants in both studies completed questionnaires after each session. Perceived workload was calculated as the unweighted mean of the six NASA-TLX dimension scores (0--100) \cite{hart1988development}. Task confidence was the mean of three five-point Likert ratings covering execution correctness, process completeness, and procedural compliance. An adapted 10-item SUS assessed perceived usability, with scores ranging from 0 to 100 \cite{john2019sus}. After \system-assisted sessions, participants rated perceived guidance accuracy, acceptance of risk warnings, and overall trust in \system on five-point Likert scales.

All participants completed post-study interviews covering their experiences with both guidance methods, perceived benefits and limitations, and suggestions for improvement. We grouped recurring responses from the interview notes into themes for descriptive analysis.

\subsection{Statistical analysis of the wet-lab studies}
We analyzed each study, pairing observations by participant. Unless otherwise specified, continuous outcomes and composite scores are reported as the mean $\pm$ s.d. We assessed paired differences for normality using the Shapiro--Wilk test. Except for individual task-confidence items, primary analyses used paired $t$-tests for approximately normally distributed differences and exact Wilcoxon signed-rank tests otherwise.

Both studies used paired $t$-tests to compare counts of procedural deviations. As an exploratory analysis, we assessed between-participant variability in deviation counts using the s.d. ratio (Humation/SOP) and estimated its 95\% CI using the percentile bootstrap method with 10,000 participant-level resamples, preserving paired observations. For the Bradford protein assay, we summarized measurement validity and recovery descriptively because measurement completeness differed between conditions. We used paired $t$-tests for calibration $R^2$ and MARE and an exact Wilcoxon signed-rank test for $A_{595}$ CV, with Holm correction across the three comparisons. For the amide coupling reaction, assay-derived analyte percentages were compared using a paired $t$-test. We estimated 95\% CIs for the s.d. and CV within each condition, the s.d. ratio, and the CV difference using the percentile bootstrap method with 10,000 participant-level resamples, preserving paired observations.

Paired $t$-tests were used to compare overall NASA-TLX and adapted SUS scores in both studies. Overall task confidence was compared using an exact Wilcoxon signed-rank test in the Bradford protein assay and a paired $t$-test in the amide coupling reaction. Exploratory analyses used paired $t$-tests for individual NASA-TLX dimensions, except for effort in the amide coupling reaction. This dimension and all individual task-confidence items were analyzed using exact Wilcoxon signed-rank tests. Within each study, Holm correction was applied separately across the six NASA-TLX dimensions and the three task-confidence items. Ratings specific to \system were summarized using medians and interquartile ranges.

For sensitivity analyses, we repeated paired $t$-test comparisons using exact Wilcoxon signed-rank tests. For outcomes initially assessed with signed-rank tests, we used paired $t$-tests for task-confidence measures and exact sign tests for $A_{595}$ CV in the Bradford protein assay and effort in the amide coupling reaction. Holm correction was applied across the six NASA-TLX sensitivity analyses within each study.

For parametric comparisons, we report mean paired differences and Cohen's $d_z$ with 95\% CIs. We calculated $d_z$ by dividing the mean paired difference by the sample s.d. of the differences and estimated its CI by inverting the noncentral $t$-distribution. Rank-biserial correlations are reported for nonparametric comparisons where applicable. Statistical significance was defined as $P<0.05$, using Holm-adjusted $P$ values where applicable. Confidence intervals were not adjusted for multiple comparisons.

All analyses were performed using IBM SPSS Statistics 27.0 and Python 3.9.6 (SciPy 1.13.1 and NumPy 2.0.2).

\subsection{Use of AI-assisted tools}
The authors used ChatGPT (OpenAI) to improve the clarity and organization of the manuscript and review journal policies. Codex (OpenAI) assisted in checking consistency between the reported methods, implementation, and experimental records. The authors take full responsibility for the content and accuracy of the manuscript.

\backmatter

\bmhead*{Data availability}
The main data supporting the findings of this study are available in the main text and Extended Data. De-identified numerical data will be made publicly available upon publication. Original video and audio recordings of participants are not publicly available because they may contain identifiable information and are restricted under the informed consent agreement and applicable ethics requirements. Access to the original video and audio recordings is restricted to authorized research personnel under the informed consent agreement and applicable ethics requirements.

\bmhead*{Code availability}
We maintain the source code for this study in a private GitHub repository and will make it publicly available upon publication at \url{https://github.com/SYXcandice/Humation}.

\bmhead*{Author contributions}
Y.S. and S.Z. developed the Humation system. Y.S. designed and conducted the wet-lab studies, analyzed the data, and drafted the manuscript. S.W. and J.Z. designed the experimental protocols and standard operating procedures and contributed to data annotation and evaluation. L.L., W.L., J.Z. and J.M. helped conceive the study and critically revised the manuscript. All authors reviewed and approved the final manuscript.

\bmhead*{Competing interests}
The authors declare no competing interests.

\bmhead*{Ethics declarations}
Both studies complied with all relevant ethical regulations for research involving human participants. The Artificial Intelligence Committee of the Science and Technology Ethics Committee of Tsinghua University approved the study (approval no. THU-03-2026-0068). All participants gave written informed consent before taking part.

\bmhead*{Funding}
This work was supported by the National Science and Technology Major Project (2022ZD0114900), the Prevention and Control of Emerging and Major Infectious Diseases-National Science and Technology Major Project (2025ZD01904203), NSFC (22137005, 22227810, T2488301) and the Fundamental and Interdisciplinary Disciplines Breakthrough Plan of the Ministry of Education of China.

\clearpage
\bibliography{reference}

@article{angelopoulos2024transforming,
  author = {Angelopoulos, Angelos and Cahoon, James F and Alterovitz, Ron},
  title = {Transforming science labs into automated factories of discovery},
  journal = {Sci. Robot.},
  volume = {9},
  number = {95},
  pages = {eadm6991},
  year = {2024},
  doi = {10.1126/scirobotics.adm6991}
}

@article{canty2024reproducibility,
  author = {Canty, Richard B and Abolhasani, Milad},
  title = {Reproducibility in automated chemistry laboratories using computer science abstractions},
  journal = {Nat. Synth.},
  volume = {3},
  number = {11},
  pages = {1327--1339},
  year = {2024},
  doi = {10.1038/s44160-024-00649-8}
}

@article{wu2026ai,
  author = {Wu, Mingyu and Wang, Zhaoguo and Wang, Jiabin and Dong, Zhiyuan and Yang, Jingkai and Li, Qingting and Huang, Tianyu and Zhang, Chi and Song, Ping and Zhao, Lei and Li, Mingqiang and Zuo, Xiaolei and Wang, Fei and Fan, Chunhai and Chen, Haibo},
  title = {An {AI}-native experimental laboratory for autonomous biomolecular operations},
  journal = {Nature},
  volume = {659},
  number = {8142},
  pages = {1103--1111},
  year = {2026},
  doi = {10.1038/s41586-026-11228-6}
}

@article{wang2025leveraging,
  author = {Wang, Shuo and Zhu, Yan and Yang, Zhiwei and Luo, Xiaoyuan and Zhang, Yizhe and Fu, Peiyao and Wang, Haoran and Wang, Manning and Song, Zhijian and Li, Quanlin and Zhou, Pinghong and Guo, Yike},
  title = {Leveraging large language and vision models for knowledge extraction from large-scale image--text colonoscopy records},
  journal = {Nat. Biomed. Eng.},
  volume = {10},
  number = {5},
  pages = {996--1007},
  year = {2026},
  doi = {10.1038/s41551-025-01500-x}
}

@article{asai2026synthesizing,
  author = {Asai, Akari and He, Jacqueline and Shao, Rulin and Shi, Weijia and Singh, Amanpreet and Chang, Joseph Chee and Lo, Kyle and Soldaini, Luca and Feldman, Sergey and D'Arcy, Mike and Wadden, David and Latzke, Matt and Sparks, Jenna and Hwang, Jena D and Kishore, Varsha and Tian, Minyang and Ji, Pan and Liu, Shengyan and Tong, Hao and Wu, Bohao and Xiong, Yanyu and Zettlemoyer, Luke and Neubig, Graham and Weld, Daniel S and Downey, Doug and Yih, Wen-Tau and Koh, Pang Wei and Hajishirzi, Hannaneh},
  title = {Synthesizing scientific literature with retrieval-augmented language models},
  journal = {Nature},
  volume = {650},
  number = {8103},
  pages = {857--863},
  year = {2026},
  doi = {10.1038/s41586-025-10072-4}
}

@article{qu2026crispr,
  author = {Qu, Yuanhao and Huang, Kaixuan and Yin, Ming and Zhan, Kanghong and Liu, Dyllan and Yin, Di and Cousins, Henry C and Johnson, William A and Wang, Xiaotong and Shah, Mihir and Altman, Russ B and Zhou, Denny and Wang, Mengdi and Cong, Le},
  title = {{CRISPR-GPT} for agentic automation of gene-editing experiments},
  journal = {Nat. Biomed. Eng.},
  volume = {10},
  number = {2},
  pages = {245--258},
  year = {2026},
  doi = {10.1038/s41551-025-01463-z}
}

@article{vriza2026operating,
  author = {Vriza, Aikaterini and Prince, Michael H and Zhou, Tao and Chan, Henry and Cherukara, Mathew J},
  title = {Operating advanced scientific instruments with {AI} agents that learn on the job},
  journal = {npj Comput. Mater.},
  volume = {12},
  number = {1},
  pages = {160},
  year = {2026},
  doi = {10.1038/s41524-026-02005-0}
}

@article{wang2026making,
  author = {Wang, Zifeng and Danek, Benjamin and Yang, Ziwei and Chen, Zheng and Sun, Jimeng},
  title = {Making large language models reliable data science programming copilots for biomedical research},
  journal = {Nat. Biomed. Eng.},
  volume = {10},
  number = {8},
  pages = {1732--1746},
  year = {2026},
  doi = {10.1038/s41551-025-01587-2}
}

@article{bu2026empowering,
  author = {Bu, Dechao and Sun, Jingbo and Li, Kun and He, Zihao and Huang, Wei and Hu, Jinlin and Zhang, Shanshan and Lei, Shuangshuang and Huo, Peipei and Wang, Zhihao and Wang, Sheng and Wang, Tao and Gao, Kai and Wu, Yang and Zhao, Lianhe and Wang, Kai and Li, Gen and Song, Huan and Jin, Yang and Zhang, Kang and Chen, Runsheng and Zhao, Yi},
  title = {Empowering {AI} data scientists using a multi-agent {LLM} framework with self-evolving capabilities for autonomous, tool-aware biomedical data analyses},
  journal = {Nat. Biomed. Eng.},
  pages={1--16},
  year = {2026},
  doi = {10.1038/s41551-026-01634-6}
}

@article{irvine2025automation,
  author = {Irvine, Allison and Moustafa, Mohamed Mahmoud and Patel, Sahul and Patel, Aniket and Hardardottir, Lilja and Delvecchio, Francesca and Foreman, Taylor and Oak, Jean and Bornheimer, Scott J and Cimbro, Raffaello},
  title = {Automation of flow cytometry data analysis with elastic image registration},
  journal = {Sci. Rep.},
  volume = {15},
  number = {1},
  pages = {16949},
  year = {2025},
  doi = {10.1038/s41598-025-99118-1}
}

@article{leonov2024integrated,
  author = {Leonov, Artem I and Hammer, Alexander J. S. and Lach, Slawomir and Mehr, S Hessam M and Caramelli, Dario and Angelone, Davide and Khan, Aamir and O'Sullivan, Steven and Craven, Matthew and Wilbraham, Liam and Cronin, Leroy},
  title = {An integrated self-optimizing programmable chemical synthesis and reaction engine},
  journal = {Nat. Commun.},
  volume = {15},
  number = {1},
  pages = {1240},
  year = {2024},
  doi = {10.1038/s41467-024-45444-3}
}

@article{rapp2024self,
  author = {Rapp, Jacob T and Bremer, Bennett J and Romero, Philip A},
  title = {Self-driving laboratories to autonomously navigate the protein fitness landscape},
  journal = {Nat. Chem. Eng.},
  volume = {1},
  number = {1},
  pages = {97--107},
  year = {2024},
  doi = {10.1038/s44286-023-00002-4}
}

@article{wierenga2023pylabrobot,
  author = {Wierenga, Rick P and Golas, Stefan M and Ho, Wilson and Coley, Connor W and Esvelt, Kevin M},
  title = {{PyLabRobot}: An open-source, hardware-agnostic interface for liquid-handling robots and accessories},
  journal = {Device},
  volume = {1},
  number = {4},
  pages = {100111},
  year = {2023},
  doi = {10.1016/j.device.2023.100111}
}

@article{zhang2025multimodal,
  author = {Zhang, Zhen and Ren, Zhichu and Hsu, Chia-Wei and Chen, Weibin and Hong, Zhang-Wei and Lee, Chi-Feng and Penn, Aubrey and Xu, Hongbin and Zheng, Daniel J and Miao, Shuhan and Huang, Yimeng and Gao, Yifan and Chen, Weiyin and Smith, Hugh and Niu, Yaoshen and Tian, Yunsheng and Lu, Ying-Rui and Shao, Yu-Cheng and Li, Sipei and Wang, Hsiao-Tsu and Abate, Iwnetim I and Agrawal, Pulkit and Shao-Horn, Yang and Li, Ju},
  title = {A multimodal robotic platform for multi-element electrocatalyst discovery},
  journal = {Nature},
  volume = {647},
  number = {8089},
  pages = {390--396},
  year = {2025},
  doi = {10.1038/s41586-025-09640-5}
}

@article{avci2025integrated,
  author = {Avci, Meryem Beyza and Kocer, Furkan and Kurul, Fatma and Cetin, Arif E},
  title = {An integrated platform for liquid handling and cell imaging in life science applications},
  journal = {Nat. Commun.},
  volume = {16},
  number = {1},
  pages = {11521},
  year = {2025},
  doi = {10.1038/s41467-025-66269-8}
}

@article{bryant2023assemblytron,
  author={Bryant, Jr., John A. and Kellinger, Mason and Longmire, Cameron and Miller, Ryan and Wright, R Clay},
  title = {{AssemblyTron}: flexible automation of {DNA} assembly with {Opentrons OT-2} lab robots},
  journal = {Synth. Biol.},
  volume = {8},
  number = {1},
  pages = {ysac032},
  year = {2023},
  doi = {10.1093/synbio/ysac032}
}

@article{szymanski2023autonomous,
  author = {Szymanski, Nathan J and Rendy, Bernardus and Fei, Yuxing and Kumar, Rishi E and He, Tanjin and Milsted, David and McDermott, Matthew J and Gallant, Max and Cubuk, Ekin Dogus and Merchant, Amil and Kim, Haegyeom and Jain, Anubhav and Bartel, Christopher J and Persson, Kristin and Zeng, Yan and Ceder, Gerbrand},
  title = {An autonomous laboratory for the accelerated synthesis of inorganic materials},
  journal = {Nature},
  volume = {624},
  number = {7990},
  pages = {86--91},
  year = {2023},
  doi = {10.1038/s41586-023-06734-w}
}

@article{canty2025science,
  author = {Canty, Richard B and Bennett, Jeffrey A and Brown, Keith A and Buonassisi, Tonio and Kalinin, Sergei V and Kitchin, John R and Maruyama, Benji and Moore, Robert G and Schrier, Joshua and Seifrid, Martin and Sun, Shijing and Vegge, Tejs and Abolhasani, Milad},
  title = {Science acceleration and accessibility with self-driving labs},
  journal = {Nat. Commun.},
  volume = {16},
  number = {1},
  pages = {3856},
  year = {2025},
  doi = {10.1038/s41467-025-59231-1}
}

@article{scheurer2025role,
  author = {Scheurer, Christoph and Reuter, Karsten},
  title = {Role of the human-in-the-loop in emerging self-driving laboratories for heterogeneous catalysis},
  journal = {Nat. Catal.},
  volume = {8},
  number = {1},
  pages = {13--19},
  year = {2025},
  doi = {10.1038/s41929-024-01275-5}
}

@article{salazar2026adept,
  author = {Salazar-Villacis, Pablo and Benyahia, Brahim},
  title = {The {ADePT} framework for assessing autonomous laboratory robotics},
  journal = {Commun. Chem.},
  volume = {9},
  number = {1},
  pages = {99},
  year = {2026},
  doi = {10.1038/s42004-026-01932-9}
}

@article{kim2026organoid,
  author = {Kim, Dohui and Youn, Jaeseung and Kim, Juhyeok and Lee, Jeongmin and Yoon, Jangwon and Kim, Dong Sung},
  title = {From organoid culture to manufacturing: technologies for reproducible and scalable organoid production},
  journal = {npj Biomed. Innov.},
  volume = {3},
  number = {1},
  pages = {12},
  year = {2026},
  doi = {10.1038/s44385-025-00054-6}
}

@article{guan2023assessing,
  author = {Guan, Xue Li and Chang, Dorothy Pei Shan and Mok, Zhen Xuan and Lee, Bernett},
  title = {Assessing variations in manual pipetting: An under-investigated requirement of good laboratory practice},
  journal = {J. Mass Spectrom. Adv. Clin. Lab.},
  volume = {30},
  pages = {25--29},
  year = {2023},
  doi = {10.1016/j.jmsacl.2023.09.001}
}

@article{ozcan2026pipetting,
  author = {{\"O}zcan, {\"O}mer and Grundel, Patrick J. M. and Heijboer, Annemieke C and den Elzen, Wendy P. J.},
  title = {Pipetting performance across laboratory personnel: a comparative study},
  journal = {J. Appl. Lab. Med.},
  volume = {11},
  number = {3},
  pages = {460--469},
  year = {2026},
  doi = {10.1093/jalm/jfag006}
}

@article{yung2017fatigue,
  author = {Yung, Marcus and Manji, Rahim and Wells, Richard P},
  title = {Exploring the relationship of task performance and physical and cognitive fatigue during a daylong light precision task},
  journal = {Hum. Factors},
  volume = {59},
  number = {7},
  pages = {1029--1047},
  year = {2017},
  doi = {10.1177/0018720817717026}
}

@article{pandya2010strategies,
  author = {Pandya, Kinnari and Ray, Chad A and Brunner, Laura and Wang, Jin and Lee, Jean W and DeSilva, Binodh},
  title = {Strategies to minimize variability and bias associated with manual pipetting in ligand binding assays to assure data quality of protein therapeutic quantification},
  journal = {J. Pharm. Biomed. Anal.},
  volume = {53},
  number = {3},
  pages = {623--630},
  year = {2010},
  doi = {10.1016/j.jpba.2010.04.025}
}

@article{je2021write,
  author = {Baker, Monya},
  title = {Five keys to writing a reproducible lab protocol},
  journal = {Nature},
  volume = {597},
  number = {7875},
  pages = {293--294},
  year = {2021},
  doi = {10.1038/d41586-021-02428-3}
}

@article{shen2026exploring,
  author = {Shen, Yuxin and Liang, Wei and Ma, Jianzhu and Zhu, Yixin},
  title = {Exploring the design of {AR}-based procedural guidance tools to support reproducible laboratory workflows},
  journal = {CCF Trans. Pervasive Comp. Interact.},
  pages={1--20},
  year = {2026},
  doi = {10.1007/s42486-026-00255-x}
}

@misc{achiam2023gpt,
  author = {{OpenAI}},
  title = {{GPT-4} technical report},
  howpublished = {Preprint at \url{https://arxiv.org/abs/2303.08774}},
  year = {2023}
}

@misc{chen2024spatialvlm,
  author = {Chen, Boyuan and Xu, Zhuo and Kirmani, Sean and Ichter, Brian and Sadigh, Dorsa and Guibas, Leonidas and Xia, Fei},
  title = {{SpatialVLM}: Endowing vision-language models with spatial reasoning capabilities},
  howpublished = {In \emph{Proc. IEEE/CVF Conference on Computer Vision and Pattern Recognition} 14455--14465, IEEE},
  year = {2024},
}

@misc{munasinghe2025videoglamm,
  author = {Munasinghe, Shehan and Gani, Hanan and Zhu, Wenqi and Cao, Jiale and Xing, Eric and Khan, Fahad Shahbaz and Khan, Salman},
  title = {{VideoGLaMM}: A large multimodal model for pixel-level visual grounding in videos},
  howpublished = {In \emph{Proc. IEEE/CVF Conference on Computer Vision and Pattern Recognition} 19036--19046, IEEE},
  year = {2025},
}

@misc{xu2026expvid,
  author = {Xu, Yicheng and Wu, Yue and Yu, Jiashuo and Yan, Ziang and Jiang, Tianxiang and He, Yinan and Zhao, Qingsong and Chen, Kai and Qiao, Yu and Wang, Limin and Okumura, Manabu and Wang, Yi},
  title = {{ExpVid}: A benchmark for experiment video understanding \& reasoning},
  howpublished = {In \emph{Proc. 14th International Conference on Learning Representations} 83310--83348},
  year = {2026}
}

@article{skowronek2026multimodal,
  author = {Skowronek, Patricia and Nawalgaria, Anant and Mann, Matthias},
  title = {Multimodal {AI} agents for capturing and sharing proteomics laboratory practice},
  journal = {Mol. Syst. Biol.},
  volume = {22},
  number = {3},
  pages = {333--336},
  year = {2026},
  doi = {10.1038/s44320-025-00179-1}
}

@article{webb2025brain,
  author = {Webb, Taylor and Mondal, Shanka Subhra and Momennejad, Ida},
  title = {A brain-inspired agentic architecture to improve planning with {LLMs}},
  journal = {Nat. Commun.},
  volume = {16},
  number = {1},
  pages = {8633},
  year = {2025},
  doi = {10.1038/s41467-025-63804-5}
}

@article{qiu2024llm,
  author = {Qiu, Jianing and Lam, Kyle and Li, Guohao and Acharya, Amish and Wong, Tien Yin and Darzi, Ara and Yuan, Wu and Topol, Eric J},
  title = {{LLM}-based agentic systems in medicine and healthcare},
  journal = {Nat. Mach. Intell.},
  volume = {6},
  number = {12},
  pages = {1418--1420},
  year = {2024},
  doi = {10.1038/s42256-024-00944-1}
}

@article{feng2026agentic,
  author = {Feng, Bin and Walther, Peter and Zhang, Leili and Coyle, Reid A and Kim, Seongmin and Mandal, Abhijoy and Zhang, Zijian and Papidocha, Sven M and Kelmanson, Anna and Segura, David Ming and others},
  title = {Agentic {AI} systems for scientific discovery},
  journal = {Nat. Rev. Methods Primers},
  volume = {6},
  number = {1},
  pages = {81},
  year = {2026},
  doi = {10.1038/s43586-026-00534-y}
}

@article{li2026agentic,
  author = {Li, Binglan and Saini, Anil Kumar and Hernandez, Jose Guadalupe and Moore, Jason H},
  title = {Agentic {AI} and the rise of in silico team science in biomedical research},
  journal = {Nat. Biotechnol.},
  volume = {44},
  number = {5},
  pages = {711--725},
  year = {2026},
  doi = {10.1038/s41587-026-03035-1}
}

@misc{cong2025labos,
  author = {Cong, Le and Smerkous, David and Wang, Xiaotong and Yin, Di and Zhang, Zaixi and Jin, Ruofan and Wang, Yinkai and Gerasimiuk, Michal and Dinesh, Ravi K and Smerkous, Alex and Shi, Lihan and Zheng, Joy and Lam, Ian and Wu, Xuekun and Liu, Shilong and Li, Peishan and Zhu, Yi and Zhao, Ning and Parakh, Meenal and Serrao, Simran and Mohammad, Imran A. and Chen, Chao-Yeh and Xie, Xiufeng and Chen, Tiffany and Weinstein, David and Barbone, Greg and Caglar, Belgin and Sunwoo, John B. and Li, Fuxin and Deng, Jia and Wu, Joseph C. and Wu, Sanfeng and Wang, Mengdi},
  title = {{LabOS}: The {AI-XR} Co-Scientist That Sees and Works With Humans},
  howpublished = {Preprint at \url{https://arxiv.org/abs/2510.14861}},
  year = {2025}
}

@misc{lin2025human,
  author = {Lin, Xinyi and Zhang, Yuyang and Gan, Yuanhang and Chen, Juntao and Shen, Hao and He, Yichun and Li, Lijun and Yuan, Ze and Wang, Shuang and Wang, Chaohao and Zhang, Rui and Li, Na and Liu, Jia},
  title = {Human-{AI} Co-Embodied Intelligence for Scientific Experimentation and Manufacturing},
  howpublished = {Preprint at \url{https://arxiv.org/abs/2511.02071}},
  year = {2025}
}

@article{sodervik2021fostering,
  author = {S{\"o}dervik, Ilona and Katajavuori, Nina and Kapp, Karmen and Laur{\'e}n, Patrick and Aejmelaeus, Monica and Siv{\'e}n, Mia},
  title = {Fostering performance in hands-on laboratory work with the use of mobile augmented reality ({AR}) glasses},
  journal = {Educ. Sci.},
  volume = {11},
  number = {12},
  pages = {816},
  year = {2021},
  doi = {10.3390/educsci11120816}
}

@misc{horvitz1999principles,
  author = {Horvitz, Eric},
  title = {Principles of mixed-initiative user interfaces},
  editor = {Williams, Marian G. and Altom, Mark W.},
  howpublished = {In \emph{Proc. SIGCHI Conference on Human Factors in Computing Systems} 159--166, ACM},
  year = {1999}
}

@article{kalyuga2009expertise,
  author = {Kalyuga, Slava and Ayres, Paul and Chandler, Paul and Sweller, John},
  title = {The expertise reversal effect},
  journal = {Educ. Psychol.},
  volume = {38},
  number = {1},
  pages = {23--31},
  year = {2003},
  doi = {10.1207/S15326985EP3801_4}
}

@misc{kwon2023efficient,
  author = {Kwon, Woosuk and Li, Zhuohan and Zhuang, Siyuan and Sheng, Ying and Zheng, Lianmin and Yu, Cody Hao and Gonzalez, Joseph E. and Zhang, Hao and Stoica, Ion},
  title = {Efficient memory management for large language model serving with {PagedAttention}},
  editor = {Flinn, Jason and Seltzer, Margo I. and Druschel, Peter and Kaufmann, Antoine and Mace, Jonathan},
  howpublished = {In \emph{Proc. 29th Symposium on Operating Systems Principles} 611--626, ACM},
  year = {2023}
}

@article{bradford1976rapid,
  author = {Bradford, Marion M},
  title = {A rapid and sensitive method for the quantitation of microgram quantities of protein utilizing the principle of protein-dye binding},
  journal = {Anal. Biochem.},
  volume = {72},
  number = {1-2},
  pages = {248--254},
  year = {1976},
  doi = {10.1016/0003-2697(76)90527-3}
}

@misc{hart1988development,
  author = {Hart, Sandra G and Staveland, Lowell E},
  title = {Development of {NASA-TLX} ({Task Load Index}): Results of empirical and theoretical research},
  series = {Advances in Psychology},
  volume = {52},
  howpublished = {In \emph{Human Mental Workload} (eds Hancock, P. A. \& Meshkati, N.) 139--183, Elsevier},
  year = {1988}
}

@misc{john2019sus,
  author = {Brooke, John},
  title = {{SUS}: A `quick and dirty' usability scale},
  howpublished = {In \emph{Usability Evaluation in Industry} (eds Jordan, P. W., Thomas, B., Weerdmeester, B. A. \& McClelland, I. L.) 189--194, Taylor \& Francis},
  year = {1996}
}

\clearpage
\begin{appendices}
\section{Extended Data}

\setcounter{figure}{0}
\setcounter{table}{0}
\renewcommand{\thefigure}{\arabic{figure}}
\renewcommand{\thetable}{\arabic{table}}
\renewcommand{\figurename}{Extended Data Fig.}
\renewcommand{\tablename}{Extended Data Table}
\ifdefined\theHfigure\renewcommand{\theHfigure}{ed.\arabic{figure}}\fi
\ifdefined\theHtable\renewcommand{\theHtable}{ed.\arabic{table}}\fi

\begin{figure}[H]
    \centering
    \includegraphics[width=\textwidth]{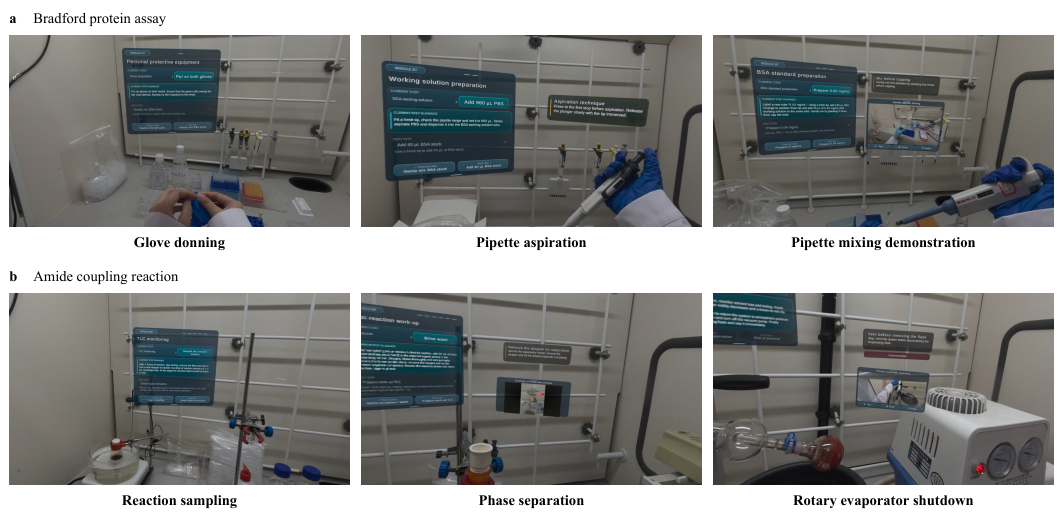}
    \caption{\textbf{Context-aware XR guidance provided by \system in wet-lab workflows.}
    \textbf{a,} Bradford protein assay. From left to right, guidance on glove donning, a technique cue for pipette aspiration, and a video demonstration of gentle pipette mixing.
    \textbf{b,} Amide coupling reaction. From left to right, timing guidance for reaction sampling, a visual reference for phase separation, and a safety reminder during rotary evaporator shutdown.}
    \label{fig:ed_xr_demonstrations}
\end{figure}

\begin{figure}[H]
    \centering
    \includegraphics[width=\textwidth]{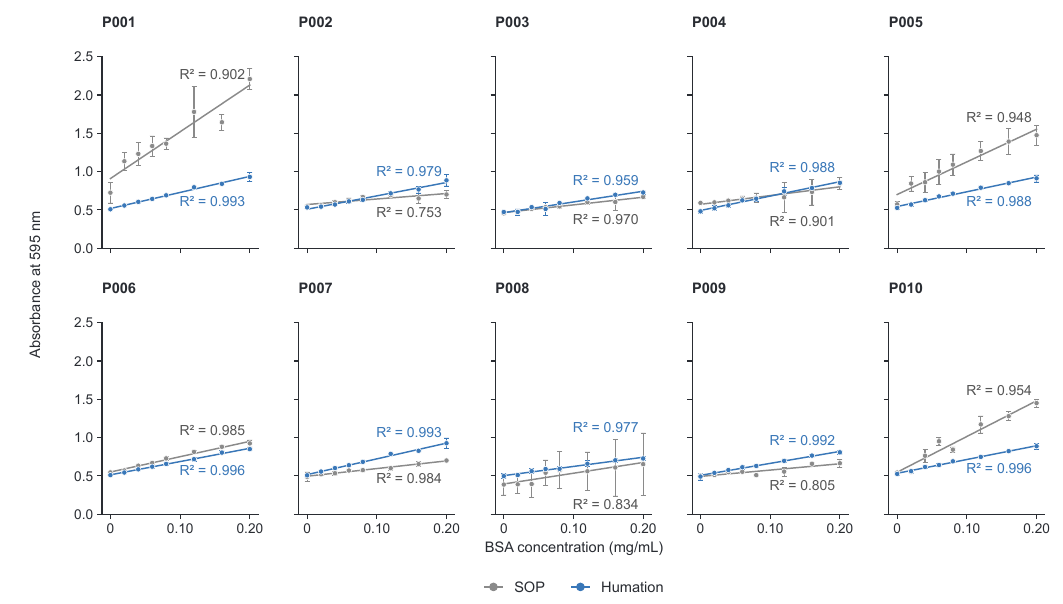}
    \caption{\textbf{Individual calibration curves for the Bradford protein assay.} Curves were fitted separately under SOP-based guidance and \system assistance ($n = 10$ participants). Points show the mean absorbance across three technical replicates, and error bars indicate $\pm$~s.d. Lines indicate linear fits with the corresponding $R^2$ values.}
    \label{fig:ed_bradford_calibration}
\end{figure}

\begin{figure}[H]
    \centering
    \includegraphics[width=\textwidth]{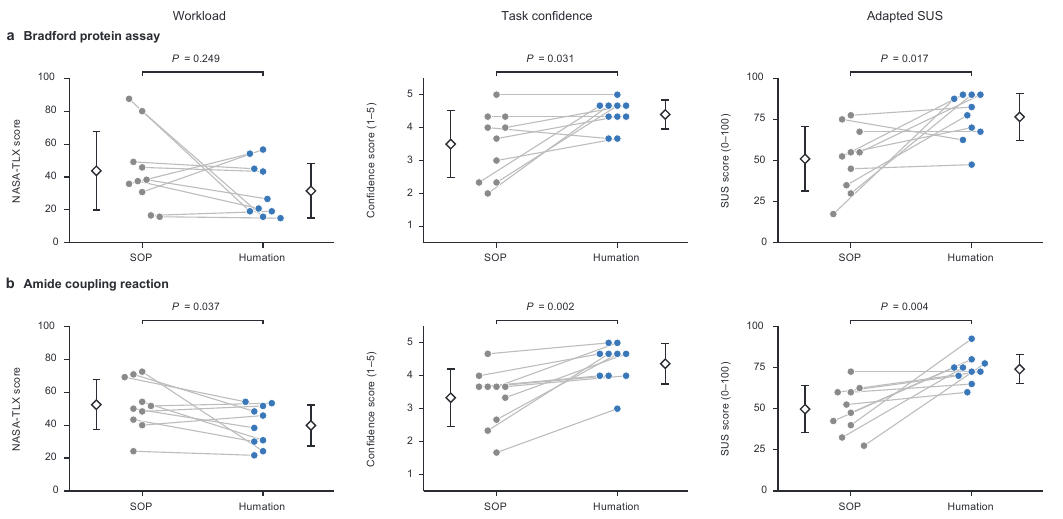}
    \caption{\textbf{Operator-reported measures across both wet-lab studies.}
    \textbf{a,} Bradford protein assay.
    \textbf{b,} Amide coupling reaction.
    Workload (NASA-TLX), task confidence, and adapted System Usability Scale (SUS) scores are shown for SOP-based guidance and \system assistance.
    Dots represent participants, lines connect paired observations, and hollow diamonds with error bars show the mean $\pm$ s.d. ($n = 10$ per workflow).
    We calculated $P$ values using two-sided paired Student $t$-tests, except for task confidence in \textbf{a}, for which we used a two-sided exact Wilcoxon signed-rank test.}
    \label{fig:ed_operator_measures}
\end{figure}

\begin{table}[!t]
\centering
\caption{\textbf{Performance of the perception agent in both experimental workflows.}}
\label{tab:pa_evaluation}
\scriptsize
\setlength{\tabcolsep}{1.5pt}
\begin{tabular}{lrrrrrrrr}
\toprule
& \multicolumn{4}{c}{Bradford protein assay}
& \multicolumn{4}{c}{Amide coupling reaction} \\
\cmidrule(lr){2-5}
\cmidrule(lr){6-9}
Metric
& Fixed & Global & w/o Voting & Full PA
& Fixed & Global & w/o Voting & Full PA \\
\midrule
Step accuracy (\%)
& 58.24 & 50.74 & 67.97 & 71.45
& 54.68 & 49.22 & 57.90 & 60.92 \\
Macro-P (\%)
& 43.17 & 42.44 & 66.91 & 70.72
& 51.74 & 53.83 & 52.85 & 54.60 \\
Macro-R (\%)
& 50.44 & 39.08 & 57.41 & 57.99
& 47.51 & 34.92 & 50.36 & 49.58 \\
Macro-F1 (\%)
& 42.26 & 34.40 & 55.01 & 55.18
& 43.79 & 32.76 & 46.21 & 46.67 \\
\midrule
Candidates/cycle
& -- & 35.00 & -- & 5.98
& -- & 42.00 & -- & 5.33 \\
Candidate recall (\%)
& -- & -- & -- & 98.52
& -- & -- & -- & 86.90 \\
Input tokens/cycle
& -- & 14,787 & -- & 8,844
& -- & 20,404 & -- & 9,908 \\
Median PA latency (s)
& -- & 5.64 & -- & 5.18
& -- & 6.55 & -- & 5.70 \\
\midrule
Spurious transitions
& -- & -- & 0.967 & 0.799
& -- & -- & 1.184 & 1.060 \\
Transition recall (\%)
& -- & -- & 67.84 & 66.08
& -- & -- & 57.96 & 58.41 \\
\bottomrule
\end{tabular}

\smallskip
\parbox{\linewidth}{\footnotesize
Results were pooled across ten participants per workflow.
Macro-P and Macro-R denote macro-precision and macro-recall, respectively.
Candidate counts and numbers of input tokens for step reasoning are means per perception cycle.
Latency is the processing time of the perception agent pipeline.
Spurious transitions are reported per 100 perception cycles.
Dashes indicate unreported comparisons.
}
\end{table}

\begin{table}[!t]
\centering
\caption{\textbf{Performance of the risk prediction agent in both experimental workflows.} SL, AE and RA denote Single LLM, All Experts and Full RA, respectively. TP, FP and FN denote true-positive, false-positive and false-negative risk predictions, respectively. Model calls and input token counts are means per scenario. Latency is the median pipeline processing time.}
\label{tab:ra_evaluation}
\scriptsize
\setlength{\tabcolsep}{3pt}
\begin{tabular}{lrrrrrrrrr}
\toprule
& \multicolumn{3}{c}{Bradford}
& \multicolumn{3}{c}{Amide}
& \multicolumn{3}{c}{Overall} \\
\cmidrule(lr){2-4}
\cmidrule(lr){5-7}
\cmidrule(lr){8-10}
Metric
& SL & AE & RA
& SL & AE & RA
& SL & AE & RA \\
\midrule
Precision (\%)
& 11.43 & 14.89 & 77.78
& 8.00 & 19.23 & 60.00
& 9.41 & 17.17 & 66.67 \\
Recall (\%)
& 44.44 & 77.78 & 77.78
& 33.33 & 83.33 & 75.00
& 38.10 & 80.95 & 76.19 \\
F1 (\%)
& 18.18 & 25.00 & 77.78
& 12.90 & 31.25 & 66.67
& 15.09 & 28.33 & 71.11 \\
\midrule
TP
& 4 & 7 & 7
& 4 & 10 & 9
& 8 & 17 & 16 \\
FP
& 31 & 40 & 2
& 46 & 42 & 6
& 77 & 82 & 8 \\
FN
& 5 & 2 & 2
& 8 & 2 & 3
& 13 & 4 & 5 \\
\midrule
LLM calls/scenario
& 1.00 & 4.00 & 2.20
& 1.00 & 4.00 & 2.30
& 1.00 & 4.00 & 2.25 \\
Input tokens/scenario
& 7,777 & 9,519 & 3,903
& 5,897 & 7,625 & 3,586
& 6,837 & 8,572 & 3,745 \\
Latency (s)
& 3.029 & 2.780 & 2.712
& 3.045 & 2.786 & 2.694
& 3.045 & 2.786 & 2.700 \\
\bottomrule
\end{tabular}
\end{table}

\clearpage

\begin{table}[!t]
\centering
\caption{\textbf{Representative extensions to the protocol graph
derived from asynchronous boundary learning.}
Examples show how observations made during experiments
informed proposals for previously unspecified risk mechanisms
and refinements to existing procedural knowledge.
Proposed extensions could address potential risks even
when the corresponding deviations were not observed
during the session.}
\label{tab:boundary_learning}
\small
\setlength{\tabcolsep}{5pt}
\renewcommand{\arraystretch}{1.3}
\begin{tabular}{
    p{0.12\linewidth}
    p{0.19\linewidth}
    p{0.27\linewidth}
    p{0.31\linewidth}
}
\toprule
\textbf{Workflow}
& \textbf{Risk topic}
& \textbf{Existing knowledge}
& \textbf{Knowledge extension} \\
\midrule

Bradford
& Pipette-tip seating
& Requirements for tip compatibility, tip replacement
and pipetting technique.
& Incomplete tip seating as a potential source of
pipetting-volume errors, with a check of tip seating
before aspiration. \\

\midrule

Amide
& Residual flask heat
& Hazards from the heated water bath and requirements
to release pressure and stop rotation
before flask removal.
& Residual heat in the evaporating flask as a
potential burn hazard, with appropriate cooling
or thermal protection before removal. \\

\midrule

Amide
& Stopper leakage
& Requirements for closing and venting the
separatory funnel during extraction.
& Improper seating of the upper stopper as a
source of leakage during inversion
and shaking. \\

\midrule

Amide
& Spatula carryover
& Prevention of reagent contamination caused
by returning a used spatula to the original
reagent bottle.
& Extension of precautions against contamination
to other reagents and stock bottles that come
into contact with a used spatula. \\

\bottomrule
\end{tabular}
\end{table}

\begin{table}[!t]
\centering
\caption{\textbf{Quantitative assessment of the appropriateness of interventions.}
Scores are shown as the mean $\pm$ s.d. We used two-sided exact Wilcoxon signed-rank tests with Holm correction across the three metrics within each evaluation set and workflow. B/E/W gives the numbers of scenarios in which Full IA scored higher than, the same as, or lower than the rule-based baseline, respectively. All statistical analyses were exploratory.}
\label{tab:ia_evaluation}
\small
\setlength{\tabcolsep}{3pt}
\begin{tabular}{llcccccc}
\toprule
\textbf{Workflow}
& \textbf{Metric}
& \textbf{Rule-based}
& \textbf{Full IA}
& $\boldsymbol{W}$
& $\boldsymbol{P}$
& $\boldsymbol{P_{\mathrm{Holm}}}$
& \textbf{B/E/W} \\
\midrule

\multicolumn{8}{l}{\textbf{All scenarios}} \\
\addlinespace[2pt]

Overall ($n=60$)
& Timing   & $4.30 \pm 1.15$ & $4.70 \pm 0.50$ & 0 & .0156 & \textbf{.0313} & 7/53/0 \\
& Strength & $4.35 \pm 1.19$ & $4.67 \pm 0.63$ & 0 & .0625 & .0625 & 5/55/0 \\
& Content  & $3.75 \pm 1.46$ & $4.47 \pm 0.85$ & 0 & .000061 & \textbf{.000183} & 15/45/0 \\
\addlinespace

Bradford ($n=30$)
& Timing   & $4.27 \pm 1.08$ & $4.60 \pm 0.56$ & 0 & .250 & .500 & 3/27/0 \\
& Strength & $4.40 \pm 1.13$ & $4.67 \pm 0.66$ & 0 & .500 & .500 & 2/28/0 \\
& Content  & $3.73 \pm 1.39$ & $4.47 \pm 0.82$ & 0 & .0156 & \textbf{.0469} & 7/23/0 \\
\addlinespace

Amide ($n=30$)
& Timing   & $4.33 \pm 1.24$ & $4.80 \pm 0.41$ & 0 & .125 & .250 & 4/26/0 \\
& Strength & $4.30 \pm 1.26$ & $4.67 \pm 0.61$ & 0 & .250 & .250 & 3/27/0 \\
& Content  & $3.77 \pm 1.55$ & $4.47 \pm 0.90$ & 0 & .00781 & \textbf{.0234} & 8/22/0 \\

\midrule
\multicolumn{8}{l}{\textbf{Strategy-triggered scenarios}} \\
\addlinespace[2pt]

Overall ($n=32$)
& Timing   & $3.88 \pm 1.41$ & $4.62 \pm 0.55$ & 0 & .0156 & \textbf{.0313} & 7/25/0 \\
& Strength & $3.97 \pm 1.49$ & $4.56 \pm 0.76$ & 0 & .0625 & .0625 & 5/27/0 \\
& Content  & $2.84 \pm 1.44$ & $4.19 \pm 1.03$ & 0 & .000061 & \textbf{.000183} & 15/17/0 \\
\addlinespace

Bradford ($n=20$)
& Timing   & $4.05 \pm 1.23$ & $4.55 \pm 0.60$ & 0 & .250 & .500 & 3/17/0 \\
& Strength & $4.25 \pm 1.33$ & $4.65 \pm 0.75$ & 0 & .500 & .500 & 2/18/0 \\
& Content  & $3.25 \pm 1.45$ & $4.35 \pm 0.93$ & 0 & .0156 & \textbf{.0469} & 7/13/0 \\
\addlinespace

Amide ($n=12$)
& Timing   & $3.58 \pm 1.68$ & $4.75 \pm 0.45$ & 0 & .125 & .250 & 4/8/0 \\
& Strength & $3.50 \pm 1.68$ & $4.42 \pm 0.79$ & 0 & .250 & .250 & 3/9/0 \\
& Content  & $2.17 \pm 1.19$ & $3.92 \pm 1.16$ & 0 & .00781 & \textbf{.0234} & 8/4/0 \\

\midrule
\multicolumn{8}{l}{\textbf{Non-triggered scenarios}} \\
\addlinespace[2pt]

Overall ($n=28$)
& All three & $4.79 \pm 0.42$ & $4.79 \pm 0.42$ & 0 & 1 & 1 & 0/28/0 \\

Bradford ($n=10$)
& All three & $4.70 \pm 0.48$ & $4.70 \pm 0.48$ & 0 & 1 & 1 & 0/10/0 \\

Amide ($n=18$)
& All three & $4.83 \pm 0.38$ & $4.83 \pm 0.38$ & 0 & 1 & 1 & 0/18/0 \\
\bottomrule
\end{tabular}

\par\smallskip
\begin{minipage}{\linewidth}
\footnotesize
Bold values indicate Holm-adjusted $P < 0.05$. When all paired differences were zero, we report $W=0$ and $P=1$ by convention. In scenarios that did not trigger strategy generation, the three metrics had identical ratings and are summarized in one row per workflow.
\end{minipage}
\end{table}

\begin{table}[!t]
\centering\small
\caption{Procedural deviation counts by participant and statistical analyses for both wet-lab studies ($n=10$ per study).}
\label{tab:ed_deviation_stats}
\setlength{\tabcolsep}{5pt}
\begin{tabular*}{\linewidth}{@{\extracolsep{\fill}}lrrrlrrr@{}}
\toprule
\multicolumn{4}{c}{Bradford protein assay} &
\multicolumn{4}{c}{Amide coupling reaction} \\
\cmidrule(lr){1-4}
\cmidrule(lr){5-8}
Participant & SOP & \system & Difference &
Participant & SOP & \system & Difference \\
\midrule
P001 & 9  & 1 & 8  & P001 & 7  & 5  & 2  \\
P002 & 9  & 1 & 8  & P002 & 8  & 1  & 7  \\
P003 & 3  & 3 & 0  & P003 & 12 & 5  & 7  \\
P004 & 13 & 2 & 11 & P004 & 20 & 7  & 13 \\
P005 & 15 & 3 & 12 & P005 & 22 & 7  & 15 \\
P006 & 5  & 1 & 4  & P006 & 22 & 12 & 10 \\
P007 & 3  & 2 & 1  & P007 & 7  & 3  & 4  \\
P008 & 14 & 3 & 11 & P008 & 10 & 7  & 3  \\
P009 & 8  & 2 & 6  & P009 & 18 & 6  & 12 \\
P010 & 10 & 1 & 9  & P010 & 16 & 3  & 13 \\
\midrule
Total & 89 & 19 & 70 & Total & 142 & 56 & 86 \\
Mean & 8.90 & 1.90 & 7.00 & Mean & 14.20 & 5.60 & 8.60 \\
s.d. & 4.306 & 0.876 & 4.190 & s.d. & 6.125 & 3.026 & 4.648 \\
\bottomrule
\end{tabular*}

\par\medskip

\begin{tabular*}{\linewidth}{@{\extracolsep{\fill}}lrr@{}}
\toprule
\textbf{Statistical analysis} & Bradford & Amide \\
\midrule
Reduction (\%) & 78.65 & 60.56 \\
95\% CI for paired difference & [4.003, 9.997] & [5.275, 11.925] \\
\addlinespace
Shapiro--Wilk $W$ & 0.918 & 0.925 \\
$P$ & 0.340 & 0.403 \\
\addlinespace
Paired $t(9)$ & 5.283 & 5.852 \\
$P$ & 0.000505 & 0.000243 \\
Cohen's $d_z$ & 1.671 & 1.850 \\
95\% CI for $d_z$ & [0.673, 2.633] & [0.789, 2.878] \\
\addlinespace
Wilcoxon $Z$ & $-2.670$ & $-2.807$ \\
Exact $P$ & 0.003906 & 0.001953 \\
\addlinespace
\textbf{Between-participant variability} & & \\
s.d. ratio (\system/SOP) & 0.203 & 0.494 \\
95\% bootstrap CI & [0.134, 0.309] & [0.252, 0.718] \\
\bottomrule
\end{tabular*}

\par\smallskip
\begin{minipage}{0.98\linewidth}\footnotesize
The two studies enrolled independent cohorts.
Differences are calculated as SOP minus \system.
All comparative tests are two-sided.
We estimated bootstrap confidence intervals using the percentile method with 10,000 paired resamples at the participant level.
\end{minipage}
\end{table}

\begin{table}[!t]
\centering\small
\caption{Calibration quality, technical repeatability and back-calculation
error in the Bradford protein assay ($n=10$).}
\label{tab:ed_bradford_calibration_stats}
\begin{tabular}{@{}lrrrrrr@{}}
\toprule
& \multicolumn{2}{c}{$R^2$}
& \multicolumn{2}{c}{$A_{595}$ CV (\%)}
& \multicolumn{2}{c}{MARE (\%)} \\
\cmidrule(lr){2-3}
\cmidrule(lr){4-5}
\cmidrule(lr){6-7}
Participant
& SOP & \system
& SOP & \system
& SOP & \system \\
\midrule
P001 & 0.902 & 0.993 & 10.95 & 2.15 & 27.13 & 4.13 \\
P002 & 0.753 & 0.979 & 4.69  & 3.95 & 51.09 & 6.63 \\
P003 & 0.970 & 0.959 & 5.48  & 4.84 & 14.53 & 24.22 \\
P004 & 0.901 & 0.988 & 10.14 & 4.25 & 12.99 & 9.80 \\
P005 & 0.948 & 0.988 & 11.60 & 3.04 & 18.23 & 10.74 \\
P006 & 0.985 & 0.996 & 2.32  & 2.67 & 11.97 & 4.44 \\
P007 & 0.984 & 0.993 & 4.27  & 2.22 & 10.41 & 3.53 \\
P008 & 0.834 & 0.977 & 44.02 & 4.82 & 51.95 & 19.84 \\
P009 & 0.805 & 0.992 & 4.07  & 3.52 & 35.74 & 5.21 \\
P010 & 0.954 & 0.996 & 5.34  & 2.57 & 27.53 & 7.10 \\
\midrule
Mean & 0.904 & 0.986 & 10.29 & 3.40 & 26.16 & 9.56 \\
s.d. & 0.081 & 0.012 & 12.28 & 1.02 & 15.64 & 7.05 \\
\midrule
\multicolumn{7}{@{}l}{\textbf{Statistical analysis}} \\
\addlinespace
Shapiro--Wilk $W$
& \multicolumn{2}{c}{0.920}
& \multicolumn{2}{c}{0.611}
& \multicolumn{2}{c}{0.964} \\
$P$
& \multicolumn{2}{c}{0.354}
& \multicolumn{2}{c}{$<0.001$}
& \multicolumn{2}{c}{0.831} \\
\addlinespace
Primary test
& \multicolumn{2}{c}{Paired $t$-test}
& \multicolumn{2}{c}{Wilcoxon}
& \multicolumn{2}{c}{Paired $t$-test} \\
Test statistic
& \multicolumn{2}{c}{$t=3.251$}
& \multicolumn{2}{c}{$Z=-2.701$}
& \multicolumn{2}{c}{$t=-3.216$} \\
Unadjusted $P$
& \multicolumn{2}{c}{0.010}
& \multicolumn{2}{c}{0.004}
& \multicolumn{2}{c}{0.011} \\
Holm-adjusted $P$
& \multicolumn{2}{c}{0.020}
& \multicolumn{2}{c}{0.012}
& \multicolumn{2}{c}{0.020} \\
\addlinespace
Mean paired difference
& \multicolumn{2}{c}{0.083}
& \multicolumn{2}{c}{$-6.89$}
& \multicolumn{2}{c}{$-16.60$} \\
95\% CI for mean difference
& \multicolumn{2}{c}{[0.025, 0.140]}
& \multicolumn{2}{c}{---}
& \multicolumn{2}{c}{[$-28.27$, $-4.92$]} \\
Cohen's $d_z$
& \multicolumn{2}{c}{1.028}
& \multicolumn{2}{c}{---}
& \multicolumn{2}{c}{$-1.017$} \\
95\% CI for $d_z$
& \multicolumn{2}{c}{[0.234, 1.787]}
& \multicolumn{2}{c}{---}
& \multicolumn{2}{c}{[$-1.773$, $-0.226$]} \\
\addlinespace
Sensitivity analysis
& \multicolumn{2}{c}{Wilcoxon}
& \multicolumn{2}{c}{Sign test}
& \multicolumn{2}{c}{Wilcoxon} \\
Exact $P$
& \multicolumn{2}{c}{0.008}
& \multicolumn{2}{c}{0.021}
& \multicolumn{2}{c}{0.020} \\
\bottomrule
\end{tabular}
\par\smallskip
\begin{minipage}{0.94\linewidth}\footnotesize
Paired differences are calculated as \system minus SOP.
All comparative tests are two-sided.
Holm correction was applied across the three primary tests.
Dashes indicate statistics not reported for the nonparametric
primary analysis.
\end{minipage}
\end{table}

\begin{table}[!t]
\centering\small
\caption{Assay-derived analyte percentages by participant
and statistical analysis for the amide coupling reaction ($n=10$).}
\label{tab:ed_chemical_outcomes}
\begin{tabular}{@{}lrrr@{}}
\toprule
Participant & SOP (\%) & \system (\%) 
& Paired difference (pp) \\
\midrule
P001 & 44.58 & 43.67 & $-0.91$ \\
P002 & 49.97 & 59.31 & $+9.34$ \\
P003 & 22.37 & 56.42 & $+34.05$ \\
P004 & 28.73 & 43.29 & $+14.56$ \\
P005 & 12.86 & 33.59 & $+20.73$ \\
P006 & 36.88 & 38.62 & $+1.74$ \\
P007 & 28.15 & 42.98 & $+14.83$ \\
P008 & 14.29 & 24.57 & $+10.28$ \\
P009 & 17.12 & 41.38 & $+24.26$ \\
P010 & 26.70 & 61.88 & $+35.18$ \\
\midrule
Mean & 28.16 & 44.57 & $+16.41$ \\
s.d. & 12.50 & 11.68 & 12.26 \\
CV (\%) & 44.37 & 26.21 & -- \\
\midrule
\multicolumn{4}{@{}l}{\textbf{Statistical analysis}} \\
\addlinespace
\multicolumn{2}{@{}l}{95\% CI for mean difference}
& \multicolumn{2}{r@{}}{[$7.64$, $25.17$]} \\
\multicolumn{2}{@{}l}{Shapiro--Wilk $W$}
& \multicolumn{2}{r@{}}{0.949} \\
\multicolumn{2}{@{}l}{Shapiro--Wilk $P$}
& \multicolumn{2}{r@{}}{0.657} \\
\addlinespace
\multicolumn{2}{@{}l}{Paired $t$-test, $t(9)$}
& \multicolumn{2}{r@{}}{4.232} \\
\multicolumn{2}{@{}l}{$P$}
& \multicolumn{2}{r@{}}{0.002} \\
\multicolumn{2}{@{}l}{Cohen's $d_z$}
& \multicolumn{2}{r@{}}{1.338} \\
\multicolumn{2}{@{}l}{95\% CI for $d_z$}
& \multicolumn{2}{r@{}}{[$0.452$, $2.189$]} \\
\addlinespace
\multicolumn{4}{@{}l}{\textbf{Sensitivity analysis}} \\
\multicolumn{2}{@{}l}{Wilcoxon signed-rank $Z$}
& \multicolumn{2}{r@{}}{$-2.701$} \\
\multicolumn{2}{@{}l}{Exact $P$}
& \multicolumn{2}{r@{}}{0.004} \\
\midrule
\multicolumn{4}{@{}l}{\textbf{Between-participant variability}} \\
\addlinespace
\multicolumn{2}{@{}l}{s.d. ratio (\system/SOP)}
& \multicolumn{2}{r@{}}{0.935} \\
\multicolumn{2}{@{}l}{95\% bootstrap CI}
& \multicolumn{2}{r@{}}{[$0.562$, $1.745$]} \\
\multicolumn{2}{@{}l}{CV difference (pp)}
& \multicolumn{2}{r@{}}{$-18.16$} \\
\multicolumn{2}{@{}l}{95\% bootstrap CI}
& \multicolumn{2}{r@{}}{[$-30.46$, $-2.26$]} \\
\bottomrule
\end{tabular}
\par\smallskip
\begin{minipage}{0.94\linewidth}\footnotesize
Values indicate assay-derived analyte percentages.
Paired differences were calculated as \system minus
SOP. Here, pp denotes percentage points.
We assessed the normality of the paired differences.
All comparative tests were two-sided.
We calculated the CV by dividing the sample standard
deviation by the corresponding mean and multiplying by 100.
We estimated bootstrap confidence intervals using the
percentile method with 10,000 paired resamples at the
participant level. We calculated all statistics
before rounding.
\end{minipage}
\end{table}

\end{appendices}

\end{document}